\documentclass[prx,twocolumn,superscriptaddress,amsmath,amssymb,floatfix]{revtex4-2}

\usepackage{graphicx}
\usepackage{placeins}
\usepackage{booktabs}
\usepackage{xcolor}
\usepackage{tikz}
\usetikzlibrary{arrows.meta,positioning,calc,fit,decorations.pathmorphing,decorations.pathreplacing}
\usepackage[utf8]{inputenc}
\usepackage[hidelinks]{hyperref}
\ifdefined\pdfminorversion\pdfminorversion=7\fi

\newcommand{\GEMS}{PIMES}
\newcommand{\GEMSlong}{physics-informed magnetic, electronic, and structural}
\newcommand{\Tc}{T_\mathrm{c}}
\newcommand{\EF}{E_\mathrm{F}}
\newcommand{\revb}[1]{#1}

\makeatletter
\def\fp@proc@H{\@booleanfalse\floats@sw}
\makeatother

\begin{document}
\raggedbottom

\title{How Training Labels and Physical Descriptors Shape Predictions of Superconducting Transition Temperatures}

\author{Akilan Ramasamy}
\email{aramasamy@tulane.edu}
\affiliation{Department of Physics and Engineering Physics, Tulane University, New Orleans, Louisiana 70118, USA}
\author{Leonardo Matone}
\affiliation{Department of Computer Science, Tulane University, New Orleans, Louisiana 70118, USA}
\author{Jorge Vega Bazantes}
\affiliation{Department of Physics and Engineering Physics, Tulane University, New Orleans, Louisiana 70118, USA}
\author{Huibo Cao}
\affiliation{Neutron Scattering Division, Oak Ridge National Laboratory, Oak Ridge, Tennessee 37831, USA}
\author{Daniel B. Straus}
\affiliation{Department of Chemistry, Tulane University, New Orleans, Louisiana 70118, USA}
\author{Aron Culotta}
\email{aculotta@tulane.edu}
\affiliation{Department of Computer Science, Tulane University, New Orleans, Louisiana 70118, USA}
\author{Jianwei Sun}
\email{jsun@tulane.edu}
\affiliation{Department of Physics and Engineering Physics, Tulane University, New Orleans, Louisiana 70118, USA}
\author{Ruiqi Zhang}
\email{rzhang16@tulane.edu}
\affiliation{Department of Physics and Engineering Physics, Tulane University, New Orleans, Louisiana 70118, USA}

\date{\today}

\begin{abstract}
Predicting the superconducting transition temperature $\Tc$ with machine
learning is a central topic in condensed-matter physics and materials science.
Two limitations are the reliability of experimental training labels and
how materials are represented. We audit a widely used SuperCon-derived
dataset, where $\Tc=0$ can mean either that no transition was observed
down to the experimental limit or that no $\Tc$ was reported. We resolve
3{,}236 of 3{,}966 such entries. In cross-validation grouped by chemical
system on the same 7{,}935 verified compounds, label curation lowers mean
squared logarithmic error by about a third across three feature sets and five models, including three graph neural networks.
We also develop 51 physics-informed magnetic, electronic, and structural
(PIMES) features encoding carrier doping relative to the undoped parent,
active-site geometry, magnetic impurities, local magnetism, and the density
of states at the Fermi level. We estimate the latter from available
Materials Project data for the parent without new first-principles
calculations. With curated labels, composition plus PIMES gives the lowest
error among the three XGBoost representations at every training size tested.
Adding PIMES lowers mean test error
by 1.4--8.5\% across two tree ensembles and three graph neural networks,
including pretrained models. These results demonstrate the importance of
reliable experimental labels and compact physics-informed descriptors
for predicting $\Tc$.
\end{abstract}

\maketitle

\section{Introduction}
\label{sec:intro}

Superconductors carry current without loss and already power MRI scanners,
fusion magnets and quantum processors~\cite{Yao2021,Whyte2016,Kjaergaard2020},
but the cooling they require limits their wider use. Finding materials with
higher superconducting transition temperatures $\Tc$ therefore remains a
central goal~\cite{Boeri2022}. Three groups recently reported the onset of
superconductivity near 270~K in La--Sc--H hydrides, albeit under extreme
pressures~\cite{Song2026,Du2026,Wu2026}. The theory of electron--phonon
coupling~\cite{FelicianoRMP2017} provides a basis for predicting
$\Tc$ in conventional superconductors and has guided the discovery
of high-temperature superconducting
hydrides~\cite{Li2014H2S,Duan2014H3S,He2024LaScH}. For unconventional superconductors, the search
still relies heavily on experiment and chemical intuition. In the cuprates,
the pairing mechanism remains debated decades after their
discovery~\cite{Bednorz1986}. Theories of intertwined orders explore how
spin order, charge order, and superconductivity influence one another in
these materials~\cite{Fradkin2015}. No unified theory yet explains superconductivity across material classes, and microscopic pairing theories do not yet provide a general framework to guide the search for new superconductors beyond the conventional, phonon-mediated ones.

Machine learning offers a different route, but it needs large and reliable
training sets.
First-principles calculations provide large datasets for many materials properties~\cite{Jain2013},
but predicting $\Tc$ across families remains difficult, and even electron--phonon calculations for
conventional superconductors are costly~\cite{Bercx2025,Gibson2026,Wang2026EPC}. Computed datasets
therefore cover mainly conventional, phonon-mediated superconductors, and none spans the
unconventional families. Models instead rely heavily on SuperCon, a database of experimental
superconductivity records~\cite{SuperCon}, which are limited in number and noisy. Stanev \textit{et al.} curated its inorganic records into a widely used table of 16{,}414 entries
that pairs chemical formulas with transition temperatures and records unreported values as
$\Tc=0$~\cite{Stanev2018}.

\begin{figure*}[tp]
\centering
\resizebox{\textwidth}{!}{\input{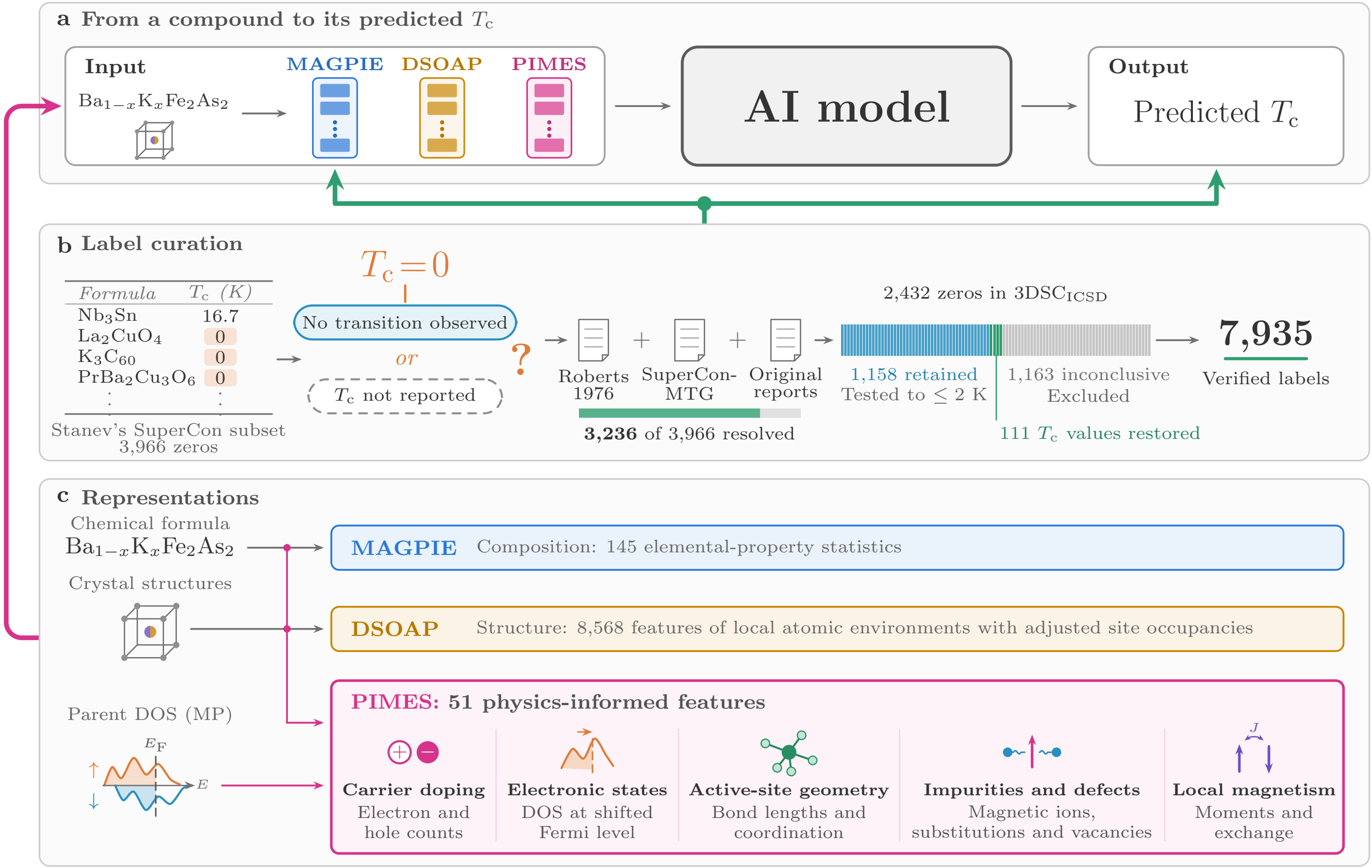}}
\caption{Overview of this work. (a) Workflow. An artificial intelligence (AI) model predicts the superconducting
transition temperature $\Tc$
using features as inputs.
(b) Label curation. A zero in Stanev's SuperCon subset~\cite{Stanev2018} can represent a compound with
no observed transition (La$_2$CuO$_4$), a missing transition temperature
(K$_3$C$_{60}$, about 18~K), or a compound measured only above the relevant temperature, without a transition (PrBa$_2$Cu$_3$O$_6$, to 4.2~K).
Roberts's survey~\cite{Roberts1976}, the Materials Theory Group's
SuperCon release (SuperCon-MTG)~\cite{Adiga2026} and original reports
resolve 3{,}236 of 3{,}966 zeros. Of 2{,}432 zeros in the 3D superconductor
dataset (3DSC)~\cite{Sommer2023} matched to the Inorganic Crystal Structure
Database (ICSD), we retain 1{,}158 (no transition down to 2~K or below),
restore 111 measured $\Tc$ values and exclude 1{,}163 inconclusive entries,
leaving 7{,}935 verified labels.
(c) Representations. MAGPIE (Materials-Agnostic Platform for Informatics and
Exploration)~\cite{Ward2016} encodes composition (145 features).
DSOAP (Disordered Smooth Overlap of Atomic Positions)~\cite{Bartok2013,Sommer2023}
encodes occupancy-adjusted atomic environments (8{,}568 features).
The 51 \GEMSlong\ (\GEMS) features describe doping, electronic states,
active-site geometry, impurities and defects that can disrupt Cooper
pairing, and local magnetism. We use available parent densities of states
(DOS) from the Materials Project (MP)~\cite{Jain2013} for Fermi-level
shifts and original ICSD structures for moments and exchange.}

\label{fig:schematic}
\end{figure*}

Most models learn from the chemical formula or the crystal structure.
Early models used elemental-property statistics with random
forests~\cite{Ward2016,Stanev2018} or gradient boosting~\cite{Hamidieh2018},
and later networks learned representations directly from the
formula~\cite{Goodall2020,Wang2021CrabNet,Konno2021}. A formula alone,
however, cannot distinguish polymorphs or locate a dopant. To make
structural representations possible, 3DSC matched compositions in
Stanev's subset to three-dimensional crystal structures~\cite{Sommer2023}.
These structures enabled local-environment fingerprints~\cite{Bartok2013,Sommer2023},
distributions of neighboring-atom properties~\cite{Lesser2025}, and crystal-graph
and equivariant networks~\cite{Zhang2024SCM,Chen2024SODNet,Zhang2026EN}.
Both routes reach high accuracy when related compounds are split at random
between training and test sets, but much of it comes from interpolating
within doping series, and accuracy falls sharply when groups of related
compounds are held out~\cite{Meredig2018}. Structure also adds less than
expected. In the 3DSC benchmark, adding about 8{,}000 structural features
to composition lowered the error by less than 10\%~\cite{Sommer2023}.
Composition and structure describe which elements are present and how
their atoms are arranged, leaving models to infer how doping changes the
carrier count and the electronic states available to those carriers. They
also generally leave local magnetic moments and their exchange
interactions implicit, even in families where spin correlations matter.

Physics-informed machine learning offers a way forward by building known physics into the
model~\cite{Karniadakis2021}, and in materials science the most direct way to do so is to choose descriptors
that carry the relevant physics~\cite{Ghiringhelli2015}. For example, quantities linked to $\Tc$ include the
CuO$_2$-plane hole count~\cite{Presland1991} and apical-oxygen distance~\cite{Ohta1991,Pavarini2001} in cuprates,
anion height in iron pnictides~\cite{Mizuguchi2010,Kuroki2009}, the density of states at the Fermi
level~\cite{McMillan1968}, and pair breaking by magnetic ions~\cite{AbrikosovGorkov1961,Fehrenbacher1993}.
In hydrides, Belli \textit{et al.}~\cite{Belli2025} improved
$\Tc$ predictions by combining descriptors derived from the
electron localization function with symbolic regression.
Lesser \textit{et al.}~\cite{Lesser2025} showed that electron-affinity differences between neighboring atoms and their interatomic
distances organize $\Tc$ across families. Their model used this local bonding information to guide the discovery
of PtPb$_3$Bi~\cite{Lesser2025}.

Doping remains difficult to represent. Compounds derived from the same parent can have similar representations
even in models that incorporate electronic structure~\cite{Xu2026}, although their carrier counts and transition
temperatures differ. Some approaches require a first-principles calculation for each
compound~\cite{Zhang2025SuperBand,Li2025Bands,Pires2026,Gibson2025}. Others require its family to be known in
advance~\cite{Zhou2026HGTC}. We therefore seek descriptors that track doping relative to the parent, and describe
the electronic states at the doped Fermi level, the geometry of the active site, and local magnetism, using
available structural and electronic data without a new calculation or a family label.

Beyond the choice of descriptors, a central problem is the meaning of $\Tc=0$. This label is assigned to
27\% of entries in the subset of 3DSC matched to structures from the Inorganic Crystal Structure Database
(ICSD)~\cite{Zagorac2019}, denoted as 3DSC$_\mathrm{ICSD}$~\cite{Sommer2023}. A zero can mean that no
transition was observed down to the lowest temperature tested or that no transition temperature was
reported~\cite{Stanev2018}. A recent release rechecked some zeros but omitted others without recording
why~\cite{Adiga2026}. We audit these labels against compilations and original reports and document which
we retain, correct, or exclude (Fig.~\ref{fig:schematic}b). We also develop \GEMS\ (\GEMSlong) descriptors
that track doping relative to the parent and characterize local electronic and magnetic environments
(Fig.~\ref{fig:schematic}c).
We find that curating the training data lowers prediction
error by about a third across five models we test, a larger improvement than any
change of representation, and can reverse the ranking
of competing models.
With curated labels, replacing the structural fingerprint with
\GEMS\ lowers prediction error, most clearly for conventional
superconductors, where the density of states enters models of
phonon-mediated pairing.

\section{Data and physics-informed descriptors}
\label{sec:data}

\subsection{\texorpdfstring{Correcting the zero-$\Tc$ labels}{Correcting the zero-Tc labels}}
\label{sec:labels}

In 3DSC$_\mathrm{ICSD}$~\cite{Sommer2023}, we retain the structure whose original
ICSD formula most closely matches each SuperCon~\cite{SuperCon} composition.
We minimize the sum of absolute differences in elemental atomic fractions.
Ties favor the unit cell with fewer sites, then the first record in the input
table. We use the occupancies adjusted by 3DSC to match the target composition.
This gives 9{,}098 compounds in 2{,}642 chemical systems, each defined by
the elements present. The $\Tc=0$ labels inherited from Stanev
\textit{et al.}~\cite{Stanev2018} include samples with no transition
observed down to varying experimental limits, superconductors without a
recorded $\Tc$, and entries without a traceable measurement
(Fig.~\ref{fig:schematic}b). These zeros comprise 27\% of the compounds
and account for 51--53\% of the squared logarithmic error when the
three models in Sec.~\ref{sec:main} are trained and evaluated on the
original labels of all 9{,}098 compounds.

We audited all 3{,}966 zeros in the Stanev dataset using
AI-assisted information extraction and expert review of
Roberts's survey~\cite{Roberts1976}, SuperCon-MTG~\cite{Adiga2026},
and original publications (App.~\ref{app:curation}). Of the 2{,}432 zeros in
3DSC$_\mathrm{ICSD}$, we retain 1{,}158 with no transition observed down to
2~K or below, restore measured ambient-pressure $\Tc$ values for 111, and
exclude 1{,}163 with insufficient evidence for a usable label. The 7{,}935
retained compounds comprise 6{,}666 superconductors with unchanged labels,
111 with recovered $\Tc$ values and 1{,}158 verified
non-superconductors in 2{,}418 chemical systems. We refer to this
retained set as the verified dataset throughout.

For class-resolved analyses, we adopt the composition-based
classification of 3DSC~\cite{Sommer2023}. Its ``Ferrite''
category includes pnictides and chalcogenides containing
Fe, Ni or both. We refer to this category as the
Fe- and Ni-containing class throughout.

\subsection{PIMES feature computation}
\label{sec:gems}

\GEMS\ describes five physical aspects of a compound that can
influence superconductivity: carrier doping, electronic states
near the Fermi level, active-site geometry, impurities and
defects, and local magnetism (Fig.~\ref{fig:schematic}c).
We derive these descriptors from the chemical formula, the
assigned crystal structure and available electronic structure
data for the undoped parent from the Materials
Project~\cite{Jain2013}. We use the occupancy-adjusted structure
to characterize the local atomic environments and the original
ICSD structure to estimate magnetic moments and exchange
couplings.

The first four groups contribute 46 features. For local magnetism,
we reduce 42 correlated features describing moments, exchange
and related quantities to five principal components fitted
within each training fold, giving 51 features in total
(Table~\ref{tab:gems}). This reduction preserves predictive
accuracy, with a mean squared logarithmic error of 0.436
for MAGPIE+\GEMS\ compared with 0.438 using the raw features
(Sec.~\ref{sec:main}).

\paragraph*{Carriers.}
We construct an ordered structural reference from the majority
element at each site, treating cations on sites less than half
occupied as intercalants. Formal charges or, for intermetallics,
valence-electron counts give the electron change per reference
formula unit, $\delta N$, which determines the Fermi-level shift
when a suitable DOS is available. Dividing $\delta N$ by the number
of active atoms normally gives $\delta n$, positive for electrons
and negative for holes.

We distinguish insulating parents, magnetic metals and other metals
using structural motifs, composition and available parent band gaps
(App.~\ref{app:features}). Outside the insulating group, compounds
with an anion and a Cr, Mn, Fe, Co or Ni counting site are classified
as magnetic metals without assuming magnetic order.
For these metals, we determine $\delta n$ independently by charge
balance. In Ba$_{1-x}$K$_x$Fe$_2$As$_2$ (Fig.~\ref{fig:schematic}),
the structural reference switches from BaFe$_2$As$_2$ to KFe$_2$As$_2$
as $x$ crosses 0.5, whereas retaining Fe$^{2+}$ as the counting
reference gives $\delta n=-x/2$ throughout. Thus,
Ba$_{0.4}$K$_{0.6}$Fe$_2$As$_2$ has $\delta N=+0.4$ per formula
unit relative to KFe$_2$As$_2$ and $\delta n=-0.3$ per Fe relative
to BaFe$_2$As$_2$. For cuprates, $\delta n=-p$, where $p$ is the hole count
per planar Cu from charge balance, the oxygen content of
YBa$_2$Cu$_3$O$_{6+x}$~\cite{Liang2006} or chain-doping rules. In fullerides, we count carriers per
C$_{60}$ molecule.

For each group, we store six features separately: $\delta n$,
$|\delta n|$, the estimated volume and sheet carrier densities
(the latter for layered compounds), and indicators of whether
the parent is insulating and whether the carrier count is available.

\paragraph*{Density of states at the Fermi level.}
The density of states (DOS) at the Fermi level, $N(\EF)$,
helps determine the strength of electron--phonon
coupling~\cite{BCS1957,McMillan1968} and the spin
susceptibility~\cite{Scalapino2012,Mazin2008}. For eligible metallic
parents, we sum the Materials Project DOS over spins, normalize per
formula unit and apply Gaussian smoothing ($\sigma=0.05$~eV).
In the rigid-band approximation, $N(E)$ remains unchanged as doping
shifts $\EF$ to $\EF'$ according to
\begin{equation}
\int_{\EF}^{\EF'} N(E)\,dE = \delta N .
\label{eq:rigid}
\end{equation}
In NbC$_{0.99}$, carbon vacancies remove 0.04 electrons per formula
unit, lowering $\EF$ by 53~meV and the DOS from 0.757 to 0.755
states per eV per formula unit.

We record $N(\EF')$, its mean and slope within $\pm0.1$~eV,
its values per unit volume and per active unit, and the fractions
from transition-metal $d$ and B, C, N and O $p$ orbitals.
For valence-electron counting, each reference atom constitutes
one active unit, giving $N(\EF')/2$ for NbC.
An eighth feature flags DOS availability. A usable parent DOS is
available for 2{,}981 of the 7{,}935 compounds (37.6\%). The other seven features remain
undefined when the parent DOS is unavailable or fails screening
(App.~\ref{app:features}).

\paragraph*{Active site and magnetic impurities.}
We select Cu as the active element when CuO$_2$ planes are present,
Bi in bismuthates and BiS$_2$ compounds, and C in fullerides.
Otherwise, we select the element contributing most to the DOS near
$\EF'$. When the DOS is unavailable, we prioritize selected
$f$-electron elements, followed by eligible transition metals
according to abundance and other potential cations according to
electronegativity (App.~\ref{app:features}).

We record coordination, short- and long-bond counts and mean lengths,
their length ratio, the shortest active--active distance, bond-valence
sum~\cite{Brown1985,Brese1991}, active-site Madelung potential and
potential difference between long- and short-bond ligands
(Table~\ref{tab:gems}). We also record whether active atoms form
layers and the maximum number of layers per block.
In Yb$_{0.8}$Pr$_{0.2}$Ba$_2$Cu$_3$O$_{6.97}$, occupancy-weighted
averaging over two planar Cu sites and one chain Cu site gives
a coordination of 4.65. The mean long-bond length (2.306~\AA)
captures the apical-oxygen distance relevant to cuprate
$\Tc$~\cite{Ohta1991,Pavarini2001}. The anion height relevant to
iron-based superconductors~\cite{Mizuguchi2010} is not explicitly
calculated.

We record the fractions of magnetic substitutions, nonmagnetic
substitutions and vacancies on active sites. To characterize magnetic
pair breaking~\cite{AbrikosovGorkov1961}, we calculate the
concentration-weighted sum and maximum of rare-earth de Gennes
factors $(g_J-1)^2J(J+1)$, recording the combined Ce and Yb atomic
fraction separately. Since Pr can localize holes in
cuprates~\cite{Fehrenbacher1993}, we also measure the combined
Ce, Pr and Tb fraction among neighboring spacer cations and in
the nearest shell. In the example above, Pr replaces Yb, leaving
Cu sites intact and giving fractions of 6.7\% and 20\%, respectively.

\paragraph*{Moments and exchange.}
Motivated by the proximity of superconductivity to
antiferromagnetism~\cite{Scalapino2012}, we estimate local moments
and exchange from the original matched ICSD structure without
requiring first-principles calculations~\cite{Lane2018}.
For transition metals, we assign the allowed oxidation state
closest to the bond-valence sum and estimate the spin-only
saturation moment $2S\mu_B$ using Hund's rules with simplified
crystal-field splittings based on the local ligand geometry.
For selected $f$ ions, we use tabulated $g_JJ\mu_B$ values.
We estimate exchange between like ions from bond lengths and
angles using an empirical expression motivated by the
Goodenough--Kanamori rules~\cite{Goodenough1955,Kanamori1959}.
For exchange, we assign spin from the element and oxidation
state alone, independently of ligand geometry
(App.~\ref{app:features}). The three strongest paths ranked
by $|J|$ give $J_1$--$J_3$.

For Yb$_{0.8}$Pr$_{0.2}$Ba$_2$Cu$_3$O$_{6.97}$, the matched
YbBa$_2$Cu$_3$O$_{6.952}$ structure gives $1\mu_B$ per Cu
and $4\mu_B$ per Yb. The strongest Cu--O--Cu exchange path,
with a bond angle of $165.1^\circ$, gives an antiferromagnetic
coupling of $-116.5$~meV. Compounds sharing this structure
inherit these estimates, while separate impurity features
capture Pr substitution.

The 42 features comprise 23 describing moments, valences,
coordination and itinerancy, seven describing formula-derived
nominal valence, doping and the empirical dome, and 12 describing
exchange strengths, bond angles, antiferromagnetic path fractions
and the Curie--Weiss temperature (Table~\ref{tab:gems}).
We standardize these features and reduce them to five principal
components within each training fold, combining magnetic and
doping information.

\section{Results and Discussion}
\label{sec:results}

\subsection{Effects of label curation and PIMES on prediction error}
\label{sec:main}
\label{sec:descriptors}

\begin{figure*}[t]
\centering
\includegraphics[width=\textwidth]{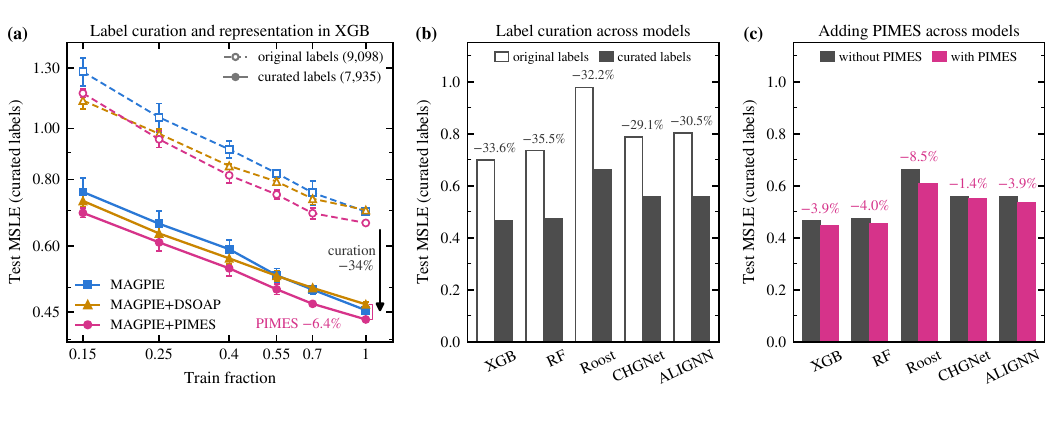}
\caption{\textbf{Effects of label curation and PIMES on prediction error.}
(a) XGBoost learning curves for three input representations. Open symbols
and dashed lines denote training on the original data (9{,}098 compounds).
Filled symbols and solid lines denote training on the curated data
(7{,}935 compounds). Training fractions refer to chemical systems. The vertical axis
gives the mean squared logarithmic error (MSLE) on held-out compounds.
Points and error bars show the mean and standard deviation over three
seeds. At full training size, the
arrow shows the effect of curation for MAGPIE+PIMES and the bracket
shows the effect of replacing DSOAP with PIMES.
(b) Effect of label curation across five models without PIMES.
(c) Effect of adding PIMES to each model trained on curated labels
(Table~\ref{tab:gnn}). In (b) and (c), XGBoost (XGB) and random forest (RF) use
MAGPIE+DSOAP as their baseline. For each model, we hold out
the same chemical systems under both training conditions.
All models are evaluated against the same 7{,}935 curated
labels, with test MSLE averaged over three random seeds.
Percentages indicate the relative change in MSLE, with
negative values denoting improvement.
}
\label{fig:labels}\label{fig:lc}\label{fig:gnn}
\end{figure*}

\paragraph*{Effect of label curation.}
To separate the effects of label curation and feature choice, we compare
three representations using the same gradient-boosted decision-tree
model, XGBoost~\cite{Chen2016}, with fixed hyperparameters. MAGPIE alone
summarizes the chemical formula through 145 statistics of elemental
properties~\cite{Ward2016}. MAGPIE+DSOAP, the standard 3DSC
baseline~\cite{Sommer2023,Bartok2013}, adds 8{,}568 features describing
local atomic environments and site occupancies (App.~\ref{app:baselines}).
MAGPIE+\GEMS\ combines the same composition features with the 51
physics-informed descriptors introduced in Sec.~\ref{sec:gems}.
For each representation, we train separately on the original and curated
data and evaluate both models against the same 7{,}935 curated labels.
Our metric, mean squared logarithmic error (MSLE), averages the squared
differences between predicted and measured $\ln(1+\Tc)$, with $\Tc$ in
kelvin. Positive reductions in MSLE indicate improvement over training
on the original data.

Random cross-validation can overestimate predictive accuracy when
members of a doping series appear in both training and test sets.
For a composition-based random forest, Meredig \textit{et al.}~\cite{Meredig2018}
found that the median Pearson correlation between predicted and measured
$\log(\Tc)$ fell from 0.87 under random cross-validation to 0.30 when
entire clusters of chemically similar compounds were held out.
We therefore use five-fold cross-validation grouped by chemical system,
keeping compounds with the same constituent elements in one fold
regardless of their proportions. We predict each fold using the other
four for training. To estimate 95\% confidence intervals for error
reductions, we resample chemical systems with replacement 5{,}000 times,
keeping each system's compounds together and using identical resamples
for both models (App.~\ref{app:protocol}).

In Fig.~\ref{fig:labels}(a), moving from an open to a
filled symbol of the same shape shows the effect of curation at a fixed training
fraction. At full training size, MSLE falls from 0.696 to 0.453 for MAGPIE, from
0.701 to 0.465 for MAGPIE+DSOAP, and from 0.663 to 0.436 for MAGPIE+\GEMS. These
reductions of about one third (34--35\%) come with a 13\% smaller training set. For
MAGPIE+\GEMS, $R^2$ in kelvin rises from 0.66 to 0.84 and mean absolute error
falls from 8.9 to 6.4~K. To measure how much training data are needed, we vary
the fraction of training chemical systems from 15\% to 100\%, hold the test fold fixed, and average
errors over three training-subset seeds. With curated labels, MAGPIE trained on just 25\% of the training
chemical systems achieves an MSLE of 0.660, comparable to the lowest
error among the three models trained on all available systems with
the original labels (0.663 for MAGPIE+\GEMS).

To test whether the benefits of label curation extend to previously
published models, we reimplement four of them and evaluate each on
the same 7{,}935 verified compounds (Fig.~\ref{fig:litlabels} and
App.~\ref{app:pipelines}). For the random forest of Stanev
\textit{et al.}~\cite{Stanev2018} and the two gradient-boosted
models of Sommer \textit{et al.}~\cite{Sommer2023}, which we train
on $\ln(1+\Tc)$ and $\mathrm{arcsinh}(\Tc/2)$, respectively,
curation lowers MSLE by 29.5--34.3\% and increases $R^2$ in kelvin
by up to 0.23 on the superconductors. Hamidieh's
model~\cite{Hamidieh2018}, trained directly on $\Tc$ in kelvin,
shows no statistically significant change in overall MSLE.
Its predictions improve for superconductors but worsen for
verified non-superconductors. One possible explanation is that
training on squared errors in kelvin gives substantially greater
weight to high-temperature superconductors.

\begingroup\widowpenalty=10000 Label curation also changes which model performs best. Among
the seven models compared in Fig.~\ref{fig:litlabels},
Hamidieh's has the lowest MSLE when trained on the original
labels. With curated training labels, MAGPIE+\GEMS\ performs
best, with an MSLE 23.5\% below Hamidieh's (95\% interval,
16.0--30.3\%). Previous work has shown that errors in test labels can
alter model rankings in image and text
benchmarks~\cite{Northcutt2021}. Here, curating the training data reverses the ranking even when
the evaluation labels remain fixed.\par\endgroup

\par\addvspace{9pt}
\noindent\begin{minipage}{\columnwidth}
\begin{table}[H]
\caption{Effects of the two curation steps, applied separately and together.
Entries are the cross-validated MSLE of MAGPIE at full training size, averaged
over three seeds. Only the training data change between rows. All rows are
scored on the same 7{,}935 retained compounds using their curated labels.
SC denotes superconductors. The second row drops inconclusive zeros, and the third restores measured $\Tc$ values.}
\label{tab:curation}
\setlength{\tabcolsep}{4pt}
\begin{ruledtabular}
\begin{tabular}{lcccc}
Training data        & All     & Unchanged & Non-SC  & Recovered \\
                     &         & SC        &         & SC \\
                     & 7{,}935 & 6{,}666   & 1{,}158 & 111 \\
\hline
Original             & 0.696   & 0.670     & 0.729   & 1.940 \\
Drop 1{,}163        & 0.469   & 0.357     & 1.049   & 1.152 \\
Recover 111      & 0.665   & 0.634     & 0.757   & 1.582 \\
Both (curated)       & 0.453   & 0.324     & 1.162   & 0.836 \\
\end{tabular}
\end{ruledtabular}
\end{table}
\end{minipage}\par\addvspace{9pt}

\paragraph*{Which curation step drives the gain?}
Table~\ref{tab:curation} compares four training conditions on the same
verified test compounds. Removing the 1{,}163 inconclusive zeros
lowers MAGPIE's overall MSLE from 0.696 to 0.469, a 33\% reduction. Recovering the
111 measured transition temperatures alone lowers it to 0.665, a 4\% reduction
(App.~\ref{app:curation}).
Applying both steps brings it to 0.453. Removal accounts for most of the gain
whichever step comes first. Error roughly halves for the 6{,}666 superconductors
whose labels were unchanged (0.670 to 0.324), and falls from 1.940 to 0.836
for the 111 recovered superconductors. One possible explanation for the gain on
unchanged superconductors is that inconclusive zeros teach the model to predict
lower $\Tc$ for nearby members of doping series. For the 1{,}158 verified
non-superconductors, error rises from 0.729 to 1.162. This increase matters for materials screening, where overestimating
$\Tc$ for non-superconductors can lead to unnecessary experimental
tests, a risk that evaluations restricted to superconductors overlook.

\paragraph*{Effect of PIMES at fixed training labels.}
Comparing the filled symbols in Fig.~\ref{fig:labels}(a) isolates the effect of
the representation. MAGPIE+\GEMS\ gives the lowest MSLE at every training
fraction tested. At full training size, keeping the 145 MAGPIE features
and replacing 8{,}568 DSOAP features with 51 \GEMS\ features lowers MSLE by
6.4\% (95\% interval, 1.6--10.7\%). MAGPIE+\GEMS\
reaches the full-data MAGPIE+DSOAP error with about 70\% of the training
chemical systems. Composition alone is a strong baseline. Adding DSOAP gives a small
gain at lower training fractions, but its full-data error is higher than
MAGPIE's (0.465 versus 0.453). Adding \GEMS\ lowers the composition-only error
by up to 8.7\% (95\% interval, 6.1--11.5\%) at 15\% of the training systems.
At full training size, the estimated reduction relative to MAGPIE
alone is 3.9\% (95\% interval, $-0.4\%$ to $7.9\%$).
Adding DSOAP to MAGPIE+\GEMS\ gives no clear improvement (estimated
reduction, $-2.6\%$, 95\% interval, $-7.1\%$ to $1.6\%$,
App.~\ref{app:controls}).
To test how well the models follow changes among compounds with the same
elements, we also compare deviations from the respective predicted and measured means within each chemical system.
On this measure, $R^2$ in kelvin rises from 0.285 with MAGPIE to 0.314 with DSOAP
and 0.343 with \GEMS. This improvement is consistent with the descriptors
supplying information that varies within a doping series, such as the carrier
count and the density of states at the doped Fermi level.

\begin{figure*}[t]
\centering
\includegraphics[width=\textwidth]{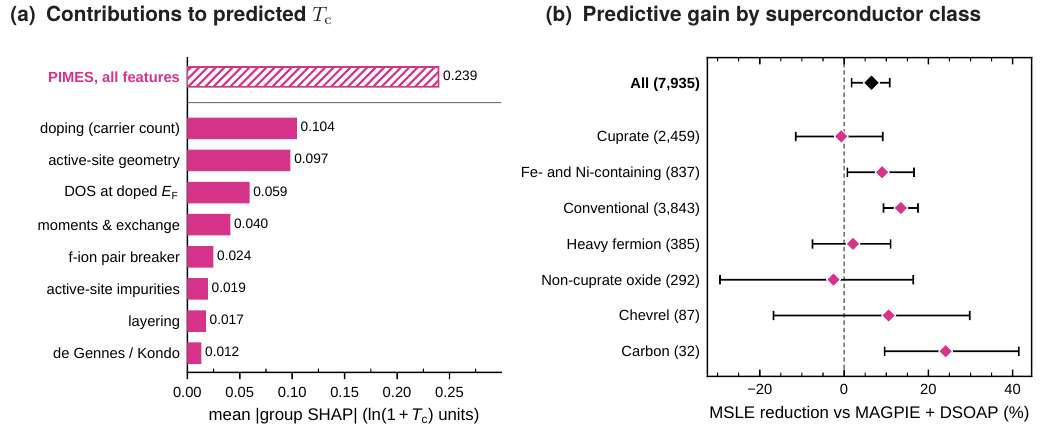}
\caption{\textbf{Feature contributions and predictive gains across superconductor classes.}
(a) We sum signed SHAP contributions within each group for each compound,
take the absolute value and average over the 7{,}935 out-of-fold
MAGPIE+\GEMS\ predictions for seed zero. Values are in units of $\ln(1+\Tc)$.
The hatched bar treats all \GEMS\ features as one group.
(b) At full training size, after averaging predictions over three seeds, the percentage reduction in test MSLE is
$100(1-e_{\mathrm{PIMES}}/e_{\mathrm{DSOAP}})$, where $e_{\mathrm{PIMES}}$ and $e_{\mathrm{DSOAP}}$
are the errors of MAGPIE+\GEMS\ and MAGPIE+DSOAP, respectively. Positive values favor \GEMS.
Parentheses give compound counts. Error bars are 95\% intervals from 5{,}000 bootstrap resamples
of chemical systems within each group.}
\label{fig:shap}\label{fig:classgain}
\end{figure*}

\paragraph*{Effects across five learners.}
Tree ensembles and graph neural networks represent materials in different
ways~\cite{Xie2018,Chen2019,Choudhary2021,Dunn2020}. We compare XGBoost and
random forest, both using MAGPIE+DSOAP as their baseline, with three learned
representations. Roost builds a graph from the chemical formula and is trained
from scratch~\cite{Goodall2020}. CHGNet~\cite{Deng2023} uses a crystal encoder pretrained on
about 1.5 million structures from density-functional theory (DFT) calculations.
We freeze that encoder and train a prediction head with two hidden layers~\cite{Deng2023}.
ALIGNN~\cite{Choudhary2021} uses a crystal graph with bond-angle information. We start from a model
pretrained on DFT electron--phonon transition temperatures and fine-tune all its
weights on the experimental data~\cite{Choudhary2021,Cerqueira2024}.

Figure~\ref{fig:labels}(b) compares original and curated training labels with
PIMES absent in both runs. For each model, we hold out the same chemical
systems in both runs and score the same 7{,}935 curated labels.
Curation lowers mean test MSLE by 29--36\% across the five models.

Figure~\ref{fig:labels}(c) holds the labels fixed at their curated values and adds
PIMES to each baseline, including MAGPIE+DSOAP for the tree models.
For Roost and CHGNet, we combine the features learned by each
network with the \GEMS\ descriptors and use them together to
predict $\Tc$. Since ALIGNN is already pretrained to predict
$\Tc$, we retain its prediction pathway and introduce a second
network that uses both the learned features and \GEMS\ to
correct its prediction. We initialize this correction to zero
to preserve the pretrained prediction at the start of
fine-tuning (App.~\ref{app:gnn}).
For XGBoost, adding PIMES alongside DSOAP lowers MSLE by 3.9\%
(0.4652 to 0.4471), compared with 6.4\% when PIMES replaces DSOAP in
panel (a). The reductions are 4.0\% for random forest, 8.5\% for Roost,
1.4\% for CHGNet and 3.9\% for ALIGNN. The paired 95\% intervals exclude
zero for XGBoost, random forest and Roost and include zero for CHGNet
and ALIGNN (Table~\ref{tab:gnn}). With PIMES, ALIGNN has the lowest mean
MSLE among the graph models (0.5365), and XGBoost has the lowest among
the five models in panel (c). The gains across these different representations motivate a closer look at which PIMES features the model uses and where they improve prediction.

\subsection{\texorpdfstring{Which features matter, and where does PIMES help?}{Which features matter, and where does PIMES help?}}
\label{sec:shap}

We use TreeSHAP~\cite{Lundberg2017,Lundberg2020} to explain how
individual features contribute to the MAGPIE+\GEMS\ prediction of
$\ln(1+\Tc)$. Starting from the model's expected prediction over
the training distribution, TreeSHAP assigns each feature a positive
or negative contribution that raises or lowers this prediction.
For each compound, we sum the contributions within each feature
group (Table~\ref{tab:gems}) and average the absolute values of
these sums over all 7{,}935 compounds. Among the \GEMS\ groups,
carrier count, active-site geometry and the DOS at the doped Fermi
level contribute most (0.104, 0.097 and 0.059, respectively, in
units of $\ln(1+\Tc)$, Fig.~\ref{fig:shap}(a)).
To assess how strongly the model relies on \GEMS, we randomly
reassign the 51 \GEMS\ features as a single block among compounds
within each test fold, keeping the trained model, composition
features and measured $\Tc$ values unchanged. This increases
test MSLE by 102\% (Fig.~\ref{fig:perm} in
Appendix~\ref{app:ablation}).

The moments and exchange group ranks fourth among the eight
\GEMS\ groups (0.040). Shuffling its five principal components
raises test MSLE by 2.9\%, whereas retraining without them
raises it by only 0.4\% (95\% interval, $-1.1\%$ to $1.8\%$,
Table~\ref{tab:ablation}). Other features may therefore supply
some of the same information. These components combine 42
features, including nominal valences, so their contribution
cannot be attributed to magnetism alone. Magnetic impurities
and pair breakers enter separately. Moreover, our estimates
of local moments and exchange couplings can remain unchanged
across a doping series assigned the same ICSD structure.
They may thus miss how spin and charge correlations evolve
with doping, an important consideration in theories of
intertwined orders in cuprates~\cite{Fradkin2015}.

To see where \GEMS\ improves prediction, we compare test MSLE
by superconductor class (Fig.~\ref{fig:classgain}(b)).
MAGPIE+\GEMS\ has a lower MSLE than MAGPIE+DSOAP in five of
seven classes. In four of those five, it also outperforms
MAGPIE alone (Table~\ref{tab:class}). The 95\% intervals for the improvement
over MAGPIE+DSOAP exclude zero for conventional,
Fe- and Ni-containing, and carbon-based compounds.

The DOS is particularly relevant to conventional superconductors
and Chevrel phases because it enters models of phonon-mediated
pairing~\cite{McMillan1968}. For conventional superconductors,
MAGPIE+\GEMS\ lowers MSLE by 13.5\% (95\% interval, 9.3--17.5\%)
relative to MAGPIE+DSOAP. Retraining without the DOS features
raises the error in this class by 3.6\% (1.8--5.5\%),
consistent with the role of electronic structure in
phonon-mediated pairing (App.~\ref{app:ablation}).
The estimated gain over MAGPIE+DSOAP is 11\% for Chevrel
phases, with an interval that includes zero ($-16.7\%$ to
$29.8\%$), and 24\% (10--41\%) for the 32 carbon-based compounds.

In the Fe- and Ni-containing class, \GEMS\ measures carrier
doping relative to the parent. MAGPIE+\GEMS\ lowers MSLE by
9.0\% (0.8--16.6\%) relative to MAGPIE+DSOAP. Composition
alone already encodes the dopant fraction and gives a slightly
lower MSLE than MAGPIE+\GEMS\ (0.778 versus 0.793).

In cuprates, \GEMS\ describes the Cu--O geometry, the estimated
number of holes per planar Cu, $p$, and the presence of Ce, Pr
or Tb near the conducting layer. In many hole-doped cuprates,
$\Tc$ follows an approximately parabolic dependence on $p$,
with a maximum near $p=0.16$~\cite{Presland1991,Liang2006}.
For cuprates with parents classified as insulating, the mean
signed SHAP contribution of the carrier-count feature
($\delta n=-p$) follows the rising side of this dome. It
increases from $-0.134$ at $0\leq p<0.04$ to $-0.078$ at
$0.08\leq p<0.12$ and reaches $+0.021$ at $0.16\leq p<0.20$.
At higher estimated doping, the contribution levels off
at $+0.023$ for both $0.20\leq p<0.25$ and $0.25\leq p<0.30$,
showing little of the decline expected on the overdoped side.

Uncertainty in the estimated hole concentration may partly
explain this behavior. The 83 compounds with estimated
$0.25\leq p<0.30$ have a mean measured $\Tc$ of 56.6~K.
For example, Chmaissem \textit{et al.}~\cite{Chmaissem1993}
reported $\delta=0.41(2)$ and $\Tc=133$~K for
HgBa$_2$Ca$_2$Cu$_3$O$_{8+\delta}$. Assigning two holes per
excess oxygen to the three CuO$_2$ planes gives
$p=2\delta/3\simeq0.273$, where the empirical dome predicts
$\Tc=0$. Charge balance may overestimate the planar hole
concentration, or the empirical dome may differ across
cuprate families.

Encoding the dome explicitly yields no clear improvement.
Two additional features use the nominal hole count
$p_{\rm nom}$, estimated from formula valences, to describe
the distance from optimal doping, $|p_{\rm nom}-0.16|$,
and the empirical dome shape,
$\max[0,1-82.6(p_{\rm nom}-0.16)^2]$
(Table~\ref{tab:gems}). Removing both features while retaining
the planar hole estimate $p$ increases cuprate MSLE by only
0.5\% (95\% interval, $-1.1\%$ to $2.1\%$).

Overall, DSOAP, which captures the stacking of the CuO$_2$
planes, and \GEMS\ give similar gains over composition alone
for cuprates (7.3\%, $-7.4\%$ to $19.3\%$, for DSOAP and
6.6\%, $-1.4\%$ to $14.3\%$, for \GEMS).
The three models also give similar errors for heavy fermions
(within about 2\%), where our local moment estimates omit
Kondo screening, and for the more diverse non-cuprate oxides
(within about 3\%).

The 1{,}158 verified non-superconductors account for 15\%
of compounds but 36\% of the squared error of MAGPIE+\GEMS.
On this subset, MAGPIE+\GEMS\ lowers MSLE by 12.2\%
(95\% interval, 6.2--18.0\%) relative to MAGPIE+DSOAP.
Across the full dataset, MAGPIE+\GEMS\ also has the highest
ROC-AUC of the three models (0.869, App.~\ref{app:screening}).
In 86.9\% of all pairs comprising one superconductor and one
verified non-superconductor, the model predicts a higher
$\Tc$ for the superconductor. This ranking can help prioritize compounds
for experimental testing, although the success rate of a prospective
search remains to be established.

\onecolumngrid
\subsection{\texorpdfstring{What do retrospective tests tell an experimentalist?}{What do retrospective tests tell an experimentalist?}}
\label{sec:external}

\par\addvspace{9pt}
\noindent\begin{minipage}{\columnwidth}
\begin{figure}[H]
\centering
\includegraphics[width=0.98\textwidth]{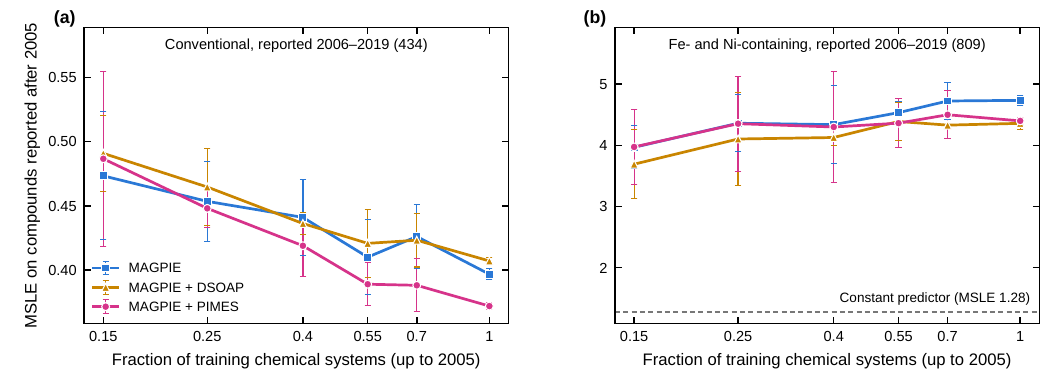}
\caption{\textbf{XGBoost learning curves for the temporal split.}
Models are trained on increasing fractions of chemical systems reported
through 2005 and tested on compounds first reported in 2006--2019 in
(a) the conventional class ($n=434$) and (b) the Fe- and Ni-containing
class ($n=809$). Points and error bars show the mean and standard
deviation over three seeds. The constant predictor ($\Tc=8.07$~K)
gives an MSLE of 1.28 (dashed line) in (b) and 1.54 in (a),
above the plotted range.}
\label{fig:temporal}
\label{fig:external}
\end{figure}
\end{minipage}\par\addvspace{9pt}
\twocolumngrid

\paragraph*{Temporal split.}
To assess how well models trained on existing data predict $\Tc$
for subsequently discovered compounds, we divide the dataset by
year of first report. This approach, known as a temporal split,
is widely used in drug discovery~\cite{Sheridan2013} and has
revealed limitations in materials property prediction~\cite{Li2023,Tshitoyan2019}.
Using the earliest record of each compound in the NIMS SuperCon
datasheet~\cite{SuperCon}, we train on the 6{,}292 verified compounds
reported through 2005 and test on the 1{,}550 first reported
between 2006 and 2019. We exclude 93 compounds with no dated record,
comprising 55 verified negatives and 38 superconductors. For percentage
reductions and rank correlations in this test, we average predictions
over seeds. Across all later compounds, adding \GEMS\ lowers the error
of composition alone by 6.6\% (4.5--8.6\%). For the 434 compounds in
the conventional class (Fig.~\ref{fig:temporal}a), MAGPIE+\GEMS\
gives the lowest mean error from 25\% of the training systems upward.
At full training size, the mean MSLE over three seeds is 0.372 for
MAGPIE+\GEMS, 0.397 for MAGPIE and 0.407 for MAGPIE+DSOAP.
For comparison, a constant predictor that assigns every compound
the training-set mean of $\ln(1+\Tc)$, corresponding to
$\Tc=8.07$~K, gives an MSLE of 1.54. Relative to MAGPIE+DSOAP, MAGPIE+\GEMS\ lowers MSLE by
an estimated 8.7\%, although the 95\% confidence interval
($-0.1\%$ to $17.6\%$) includes zero. For experimental
screening, the ability to rank candidates by $\Tc$ is
also important. MAGPIE+\GEMS\ gives the highest Spearman
rank correlation (0.63), closely followed by MAGPIE
(0.62) and MAGPIE+DSOAP (0.58).

All three models substantially underestimate $\Tc$ for the 809
compounds in the Fe- and Ni-containing class first reported after 2005
(Fig.~\ref{fig:temporal}b). At full training size, the predicted
medians range from 0.77 to 1.15~K, compared with a measured median
of 14.1~K. Their mean MSLEs range from 4.36 to 4.74, well above
that of the constant predictor (1.28). This failure dominates
the overall performance of the models in the temporal test.
These compounds constitute 52\% of the test set but account
for 90\% of the total squared logarithmic error of MAGPIE+\GEMS.
Across all 1{,}550 later compounds, the estimated MSLE reduction
for MAGPIE+\GEMS\ relative to MAGPIE+DSOAP is $-1.5\%$
(95\% interval, $-7.3\%$ to $4.8\%$).

The scarcity of representative training examples may help explain
this failure.
Of the 27 compounds assigned to the Fe- and Ni-containing
class before 2006, only 11 contain Fe. Among these, only
two superconduct, both near 3~K. More importantly, no
superconductor containing both Fe and As or both Fe and Se
appears in the training set, whereas 757 of the 809 later
compounds contain one of these combinations.
Under grouped
cross-validation, where the training data include other
chemical systems in this class, the predicted medians for these
same 809 compounds rise to 9.8--10.7~K. Konno
\textit{et al.}~\cite{Konno2021} observed a similar sensitivity
to the training data. Including just two iron-containing
superconductors in their pre-2008 training set substantially
increased the number of known iron-based superconductors for
which their model predicted a finite $\Tc$. Our results
highlight the additional challenge of predicting the magnitude
of $\Tc$. Even with physics-informed descriptors, learning the
characteristic $\Tc$ scale of a new superconducting family
remains difficult when its chemistry is poorly represented
in the training data.

\section{Conclusions and Outlook}
\label{sec:conclusions}

After auditing the 3{,}966 zeros in Stanev's dataset, we find
that curating the ICSD-matched subset lowers MSLE by about a
third for all three XGBoost representations and for three
previously published models by Stanev \textit{et al.}~\cite{Stanev2018}
and Sommer \textit{et al.}~\cite{Sommer2023}. Most of the gain
comes from excluding 1{,}163 inconclusive zeros. With curated
labels, MAGPIE trained on a quarter of the chemical systems
nearly matches the best of the three XGBoost representations trained on all systems with the
original labels. Curation changes model rankings and improves
predictions for superconductors, although MAGPIE's error rises
for verified non-superconductors.

With curated labels, MAGPIE+\GEMS\ performs best among the three
representations at every training size. At full training size,
replacing 8{,}568 DSOAP features with 51 \GEMS\ features lowers
MSLE by 6.4\% (95\% interval, 1.6--10.7\%), with gains of 13.5\%
for conventional compounds and 12.2\% for verified negatives.
Across five models, curation lowers MSLE by 29--36\%. Adding
\GEMS\ further reduces mean MSLE by 1.4--8.5\%, with significant
gains for both tree ensembles and Roost and uncertain gains for
CHGNet and ALIGNN.

Models trained on data through 2005 predict median $\Tc$ values
near 1~K for the 809 subsequently reported Fe- and Ni-containing
compounds, against a measured median of 14.1~K. Under grouped cross-validation,
which includes other chemical systems from this class in training,
the predicted medians rise to 9.8--10.7~K. This contrast raises a central question
for materials discovery. Can a more detailed description of the
interactions underlying superconductivity help predict the $\Tc$
scale of a family before many of its members have been measured?

Our estimates of local moments and exchange couplings can remain
unchanged across a doping series. First-principles calculations
could reveal how doping changes the relative energies of competing
magnetic states and how these states influence electron--phonon
coupling. Such descriptors could help models recognize similarities
in the interactions relevant to pairing across chemically distinct
families. Combining these calculations with targeted experiments
and incorporating both measured transitions and verified negative
results into training would allow us to test whether these physical
similarities can guide the discovery of new families of
unconventional superconductors.

\begin{acknowledgments}
This work was supported by the U.S. Department of Energy's
Genesis Mission under Agreement No. DE-SC0026652.
We acknowledge the use of Claude Opus 5.5, GPT-6 Astra,
and Gemini 3.8 Flash for literature searches, information
extraction, and data curation (Appendix~\ref{app:curation}).
We used ChatGPT Astra 6.3 to assist with manuscript
preparation.
\end{acknowledgments}

\section*{Data and code availability}
The curated labels, features, code, and predictions will be
made publicly available upon publication at
\url{https://github.com/aramasamy1/pimes}.
During peer review, these materials are available to editors
and reviewers upon reasonable request.
For licensed ICSD structures, we will provide collection codes
so that users with ICSD access can reconstruct the adjusted
structures using the 3DSC code~\cite{Sommer2023}.

\appendix

\section{Baseline representations}
\label{app:baselines}
\label{sec:baselines}
\paragraph*{Composition.}
MAGPIE~\cite{Ward2016} maps a formula to 145 composition-weighted statistics of 22 elemental properties, such as
electronegativity, covalent radius, valence-shell filling and the elemental magnetic moment. It encodes regularities
such as the valence-electron count of Matthias' rules~\cite{Matthias1955} indirectly, but it is blind to structure,
so polymorphs, or a dopant on a spacer site rather than in the conducting layer, look identical.

\paragraph*{Structure.}
SOAP~\cite{Bartok2013} describes the environment of each site by a smoothed density of its neighbors, expanded in
radial functions and spherical harmonics, whose rotation-invariant power spectrum resolves bond lengths,
coordination shells and bond angles. In the disordered variant (DSOAP)~\cite{Sommer2023} each neighbor is weighted
by its site occupancy, so the fingerprint changes continuously with doping. We compute DSOAP with
DScribe~\cite{Himanen2020} following the 3DSC protocol ($r_\mathrm{c}=4.27$~\AA, $\sigma=0.336$~\AA,
$n_\mathrm{max}=6$, $l_\mathrm{max}=4$, no cross-species terms), which gives 8{,}568 non-constant features. DSOAP
records coordination, bonding geometry and disorder, but not how many carriers a dopant adds, whether the parent is
an insulator or a metal, or whether a neighbor carries a local moment.

\section{Graph neural networks}
\label{app:gnn}
We compare our tree ensembles with three graph neural networks (GNNs) that build their own representation of a compound. Roost~\cite{Goodall2020} represents a compound by its stoichiometry alone: each element is a node weighted by its fraction, message passing with soft attention between elements builds a learned composition embedding, and the network is trained from scratch on our data. CHGNet~\cite{Deng2023} is a graph neural network interatomic potential pretrained on the Materials Project trajectory dataset (about 1.5 million DFT structures with energies, forces, stresses and magnetic moments). \revb{We keep its weights fixed and train only a head with two hidden layers on its pooled atom features}. ALIGNN~\cite{Choudhary2021} is a graph network that passes messages over both the bond graph and its line graph, so it encodes bond angles explicitly; we start from a published ALIGNN model pretrained to predict DFT electron--phonon \revb{$\Tc$} on the Alexandria superconductor \revb{dataset~\cite{Cerqueira2024}} and fine-tune all of its weights on the experimental labels. The three networks therefore range from no pretraining (Roost), through a frozen general-purpose foundation model (CHGNet), to a model pretrained specifically for superconductivity and then fine-tuned (ALIGNN).

\onecolumngrid
\par\addvspace{9pt}
\noindent\begin{minipage}{\columnwidth}
\begin{table}[H]
\caption{\textbf{Effect of adding PIMES to five models trained on curated labels.}
The MSLE values in Fig.~\ref{fig:labels}(c) average the out-of-fold squared
logarithmic errors over 7{,}935 compounds and three seeds.
Both tree models start from MAGPIE+DSOAP.
The paired change $\Delta$ is the MSLE with PIMES minus the baseline MSLE.
We calculate the relative reduction as $-100\Delta$ divided by the baseline
MSLE before rounding. Positive reductions indicate improvement.
The 95\% intervals use 5{,}000 paired bootstrap resamples of chemical systems.}
\label{tab:gnn}
\begin{ruledtabular}
\small
\setlength{\tabcolsep}{4pt}
\begin{tabular}{lccrcrc}
Model & Without PIMES & With PIMES & $\Delta$ & 95\% interval &
Reduction (\%) & 95\% interval (\%) \\
\hline
XGB & 0.4652 & \textbf{0.4471} & $-0.0181$ & $[-0.0257,-0.0105]$ & 3.9 & $[2.3,5.5]$ \\
RF & 0.4741 & 0.4550 & $-0.0191$ & $[-0.0304,-0.0078]$ & 4.0 & $[1.6,6.4]$ \\
Roost & 0.6626 & 0.6062 & $-0.0564$ & $[-0.1033,-0.0112]$ & 8.5 & $[1.7,14.8]$ \\
CHGNet & 0.5583 & 0.5507 & $-0.0076$ & $[-0.0412,0.0266]$ & 1.4 & $[-4.9,7.0]$ \\
ALIGNN & 0.5585 & 0.5365 & $-0.0220$ & $[-0.0534,0.0048]$ & 3.9 & $[-0.9,8.9]$ \\
\end{tabular}
\end{ruledtabular}
\end{table}
\end{minipage}\par\addvspace{9pt}
\twocolumngrid

Within each training fold we reserve 20\% of the chemical systems
to select the number of training epochs, then refit each network on
the full training fold for that many epochs. For the graph models,
we use training medians for missing values in the 46 \revb{\GEMS} features outside the moment and exchange block,
add missingness indicators and standardize the \GEMS\ inputs using
training data.
The moment and exchange block uses zero filling and five principal
components as in App.~\ref{app:protocol}. \revb{For Roost and CHGNet we join the \GEMS\ features to the pooled vector before the prediction head. For ALIGNN an additional}
branch takes the pooled graph vector and \GEMS\ features. Its final
layer starts at zero, so the initial prediction is unchanged.

\section{Model, cross-validation and metrics}
\label{app:protocol}
XGB~\cite{Chen2016} fits $\ln(1+\Tc)$ by least squares with 1{,}500 trees of depth 6, learning rate 0.02, minimum
child weight 3, and row and column subsampling of 0.8 and 0.3. The setting is identical for all representations,
with no tuning or early stopping in the primary comparison
(App.~\ref{app:tuning}). For the tree models we fill missing
MAGPIE values with zero and use DSOAP as supplied. We fill missing moment
and exchange values with zero, then standardize the 42 columns and fit
five principal components on the selected training rows before filtering
by label availability. Other undefined \GEMS\ features are coded as $-9$
for the trees.
Because superconductors come in doping series, a random split mostly measures interpolation within a
series~\cite{Meredig2018,Stanev2018}. We therefore group the five folds by chemical system, so that compounds sharing
an element set always fall in the same fold (random folds make every model appear 34--39\% more accurate;
App.~\ref{app:random}). For Fig.~\ref{fig:labels}(a) we assign folds by
chemical system and train on either the original 9{,}098 compounds or the
7{,}935 retained compounds, excluding the test fold in each case. We score
both runs on the same retained compounds using curated labels. The learning
curves sample 15--100\% of the available training systems with three seeds,
using common subsets across representations and a fixed test fold. The metric is
\begin{equation}
\mathrm{MSLE} = \frac{1}{N}\sum_{i=1}^{N}\bigl[\ln(1+\Tc^{(i)}) - \ln(1+\hat T_\mathrm{c}^{(i)})\bigr]^2 ,
\end{equation}
the metric of Ref.~\cite{Sommer2023}, where $N$ counts test compounds
and temperatures are in kelvin. For XGBoost, we compute MSLE directly
from the predicted logarithmic values, including negative predictions.
A fixed absolute error generally carries
more weight at low $\Tc$. We report relative reductions as
$100(1-e_{\mathrm{new}}/e_{\mathrm{ref}})$ for errors $e_{\mathrm{new}}$
and $e_{\mathrm{ref}}$. Figure~\ref{fig:labels} and
Tables~\ref{tab:curation} and~\ref{tab:gnn} average errors over three
seeds. Where indicated, we instead average
predictions before scoring. This gives slightly different MSLE values
(e.g., 0.436 and 0.433, respectively, for MAGPIE+\GEMS).
A bounded metric in kelvin, SMAPE, gives the same conclusions (App.~\ref{app:smape}).
We calculate within-system $R^2$ in kelvin after subtracting the system
means of measured and predicted temperatures separately, then average
$R^2$ over the three seeds. For grouped comparisons, intervals come from 5{,}000 bootstrap resamples
of chemical systems with the out-of-fold predictions held fixed. We call
a change significant when the 95\% interval excludes zero.
Class-specific and feature-ablation comparisons are exploratory,
with no adjustment for multiple comparisons. The intervals for the three curation gains at
full training size fall within 25--42\%. The $p$-values come from a paired permutation test that keeps chemical systems intact. For each system we sum the difference in squared error between the two models, flip the sign of each system's difference at random 100{,}000 times, and take $p$ as the fraction of the resulting totals that are at least as large in magnitude as the observed one, including the observed assignment in both counts (minimum $p=1/100{,}001$).

\begingroup\interlinepenalty=10000
\section{Hyperparameter tuning}
\label{app:tuning}

In the main text, we use the same XGBoost hyperparameters for all
three representations to ensure a fair comparison. To test whether
the advantage of \GEMS\ persists after tuning, we optimize the
hyperparameters of XGBoost and random forest separately for each
representation. Within each outer training split, we select the
hyperparameters by five-fold cross-validation grouped by chemical
system. The outer test folds play no role in this selection.\par\endgroup

Figure~\ref{fig:tuning} shows how training and validation errors
depend on model complexity. As the trees grow deeper in XGBoost or
the minimum number of samples per leaf decreases in random forest,
training error falls steadily, whereas validation error gradually
levels off. For XGBoost, increasing the maximum tree depth from six,
the value used in the main text, to eight yields little further
improvement in validation error. For both learners, MAGPIE+\GEMS\
gives the lowest mean validation MSLE of the three representations
at every model complexity tested. The validation advantage of \GEMS\ therefore
persists across a range of hyperparameter settings.

\onecolumngrid
\par\addvspace{5pt}
\noindent\begin{minipage}{\columnwidth}
\begin{figure}[H]
\centering
\includegraphics[width=0.98\textwidth]{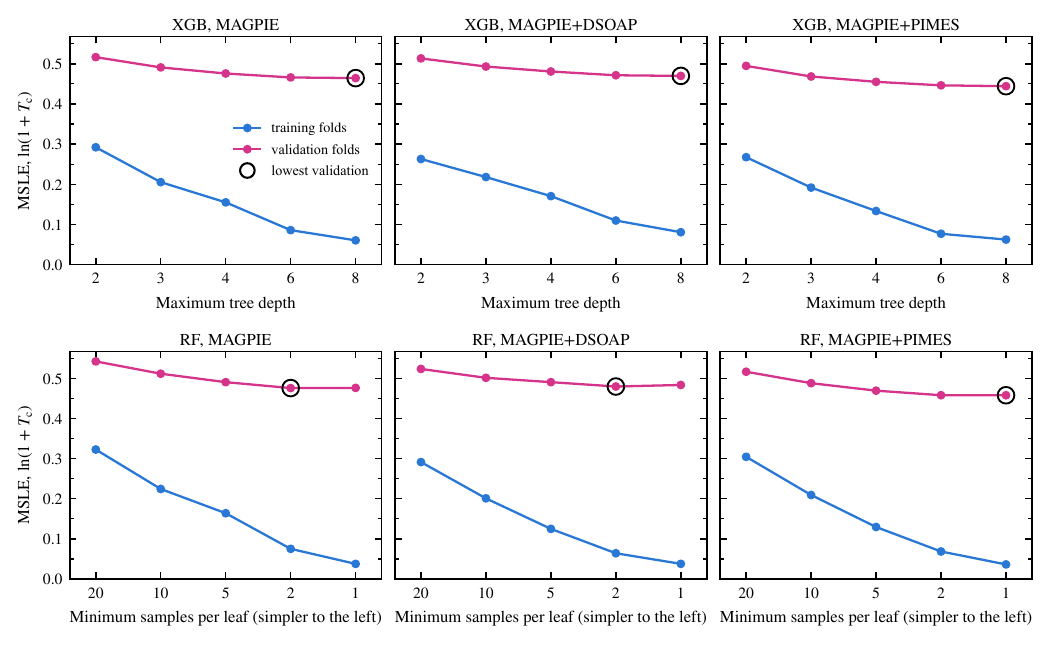}
\caption{\textbf{Effect of model complexity on training and validation
errors.} Mean MSLE for XGBoost (top) and random forest (bottom)
as a function of maximum tree depth and minimum samples per leaf,
respectively. Model complexity increases from left to right.
At each complexity, we show the setting with the
lowest mean validation MSLE across the five outer splits.
Blue and pink curves show the corresponding mean training and
validation errors.
Circles mark the minimum validation error in each panel.}
\label{fig:tuning}
\end{figure}
\end{minipage}\par\addvspace{5pt}
\twocolumngrid

\section{A second metric, SMAPE}
\label{app:smape}
MSLE measures squared errors in $\ln(1+\Tc)$. We set negative logarithmic
predictions to zero before converting to kelvin and rescore the predictions of
Fig.~\ref{fig:labels}(a) with the symmetric mean absolute percentage error,
\begin{equation}
\mathrm{SMAPE} = \frac{1}{N}\sum_{i=1}^{N}\frac{2\,|\hat T_\mathrm{c}^{(i)} - \Tc^{(i)}|}{\hat T_\mathrm{c}^{(i)} + \Tc^{(i)}} ,
\end{equation}
taken as zero when both temperatures are zero (Fig.~\ref{fig:smape}). Each compound contributes at most 2, and any
nonzero prediction for a non-superconductor scores the full 2, so SMAPE gives no credit for a nearly right
non-superconductor and is most informative on the superconductors. For the full-data comparisons we average predictions over seeds before scoring. Curation
lowers the SMAPE of every representation, by 15--16\% on all compounds and by 23--24\% on the 6{,}777
superconductors. With curated labels, MAGPIE+\GEMS\ has the lowest SMAPE at every training size, at full data
3.6\% (1.8--5.3\%) below MAGPIE+DSOAP on all compounds and 3.8\% (1.2--6.2\%) on the superconductors. {On all compounds the gain is smaller than with MSLE (6.5\%), because each compound's error is capped; on the superconductors it is similar (3.0\% with MSLE).}

\onecolumngrid
\par\addvspace{9pt}
\noindent\begin{minipage}{\columnwidth}
\begin{figure}[H]
\centering
\includegraphics[width=\textwidth]{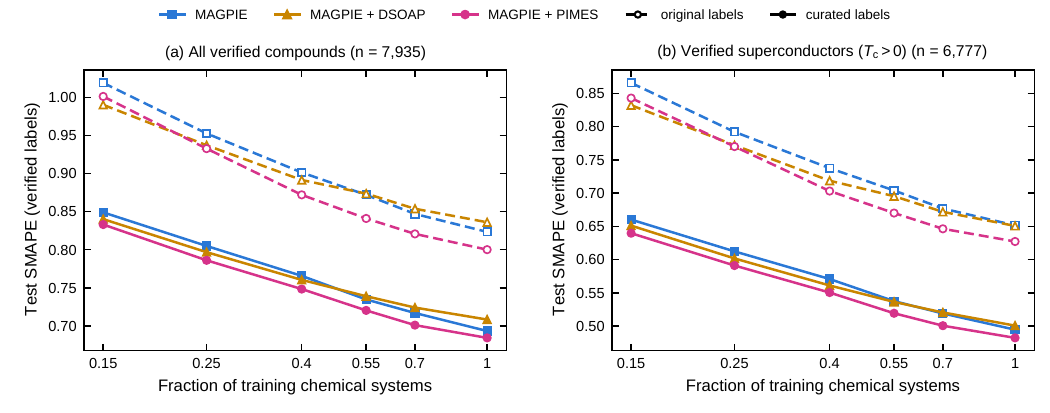}
\caption{Fig.~\ref{fig:labels}(a) rescored with SMAPE in kelvin, for (a) all 7{,}935 verified compounds and (b) the
6{,}777 superconductors. Dashed, open symbols, trained on the original labels; solid, filled symbols, trained on the
curated labels. Every model is scored against the curated labels. Points show the mean SMAPE over three seeds.}
\label{fig:smape}
\end{figure}
\end{minipage}\par\addvspace{9pt}
\twocolumngrid

\section{Label curation}
\label{app:curation}
Large language models assisted in extracting reported transition
temperatures and the lowest temperatures reached without observing
a transition from the compilations and publications below.
A domain expert (A.R.) reviewed the relevant passages recorded
in the literature entries, checked that the reported transitions
occurred at ambient pressure, and examined the reasons for
excluding individual entries. We retained a zero only when no
transition was observed down to 2~K or below and restored a
positive $\Tc$ only when an ambient-pressure transition
temperature was available. Entries with conflicting or
insufficient evidence were excluded.
Of the 3{,}966 entries with $\Tc=0$ in the Stanev dataset~\cite{Stanev2018},
3{,}236 were resolved, 2{,}959 as reports of no observed transition
and 277 as superconductors (Fig.~\ref{fig:curation}). Resolution here
identifies what the source reported. A usable training label also requires
a numerical $\Tc$ at ambient pressure or a sufficiently low test limit.
The survey of Roberts~\cite{Roberts1976}, which lists experimental limits for many negative results,
resolved 632 entries alone and 82 together with the SuperCon-MTG release~\cite{Adiga2026}, which resolved
a further 1{,}145. Every entry that the Roberts survey alone resolves as a superconductor was checked against the
scanned tables, which corrected the digitized value in 30 of 49 cases. The remaining 1{,}377 were resolved from the
source publications or the reviews and monographs that compile them.

\paragraph*{What a zero means.}
A report of no superconducting transition constrains $\Tc$ only
down to the lowest temperature tested. For the 2{,}473
cases with a stated bound, that temperature ranges from below 0.1~K to above 10~K
(median 1.6~K). Of these, 1{,}129 compounds were cooled to 1--2~K,
the range of pumped $^4$He, and 288 to 4.2~K, the boiling point of helium.
A compound tested only to 4.2~K can still superconduct at 3~K, so we keep $\Tc=0$ only for
compounds tested to 2~K or below (1{,}768 of the 2{,}959); a transition missed below that bound would change the
target by less than $\ln 3\approx1.1$. Three quarters of the 705 compounds tested only above 2~K are cuprates, and
many record not a failed search for superconductivity but its deliberate suppression, by Zn, Co or Mn on the Cu site
or Pr or Y next to the CuO$_2$ planes, measured down to 15--25~K. The 486 entries without a stated temperature (368
SuperCon-MTG decisions without a bound, 117 publications that report none and one Roberts entry) are excluded as
well.

\paragraph*{Superconductors stored as zeros.}
Of 277 entries identified as superconductors, 198 have a numerical
$\Tc$ (median 23.2~K, 33 at 77~K or above, mostly cuprates).
We exclude the 79 without a reported temperature.

\paragraph*{The curated subset of 3DSC$_\mathrm{ICSD}$.}
Of the 2{,}432 compounds of 3DSC$_\mathrm{ICSD}$ with one of these zeros, 1{,}158 are measured non-superconductors
tested to 2~K or below and 111 superconduct at ambient pressure. Excluded are the 375 tested only above 2~K, the 306
reported as non-superconducting without a bound, the 446 unresolved or conflicting, the 29 superconductors without a
reported $\Tc$, one that superconducts only under pressure and six that could not be matched to a record. With the
6{,}666 compounds whose $\Tc>0$ is unchanged, this gives the 7{,}935 compounds used throughout.

\onecolumngrid
\par\addvspace{9pt}
\noindent\begin{minipage}{\columnwidth}
\begin{figure}[H]
\centering
\includegraphics[width=\textwidth]{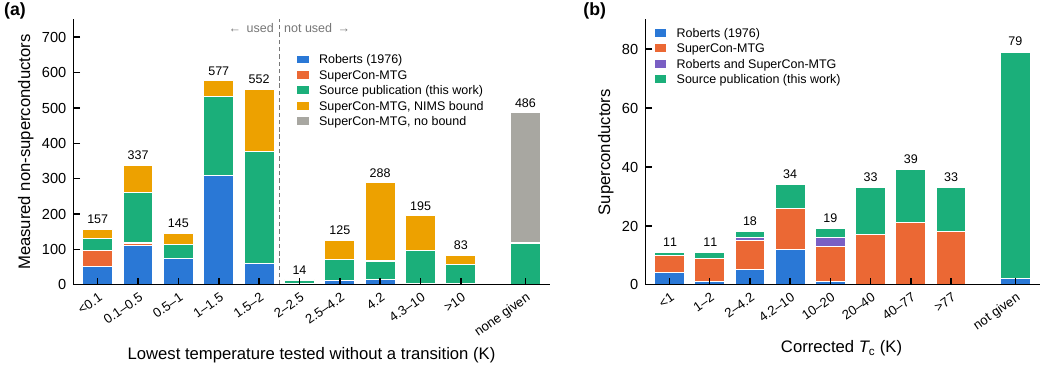}
\caption{The 3{,}236 resolved $\Tc=0$ entries, stacked by the source that resolved them. (a) The 2{,}959 reported
non-superconductors, by the lowest temperature reached without a transition (``NIMS bound'', resolved by
SuperCon-MTG, temperature from the NIMS record). Dashed line, only compounds tested to 2~K or below keep $\Tc=0$.
(b) The 277 superconductors, by their measured $\Tc$; ``not given'', superconductivity reported without a
transition temperature.}
\label{fig:curation}
\end{figure}
\end{minipage}\par\addvspace{9pt}
\twocolumngrid

\paragraph*{Removing versus relabeling.}
With the folds, seeds and settings of the main text (Table~\ref{tab:curation}),
removing inconclusive zeros lowers MSLE by 32.6\% (95\% interval,
25.5--39.1\%) when done first and by 31.8\% after relabeling. Restoring the
111 temperatures lowers MSLE by 4.4\% when done first and by 3.3\%
(95\% interval, $-2.7\%$ to $9.6\%$) after removal.

\section{Permutation importance and leave-one-group-out ablation}
\label{app:ablation}

\begin{figure}[htbp]
\centering
\includegraphics[width=\columnwidth]{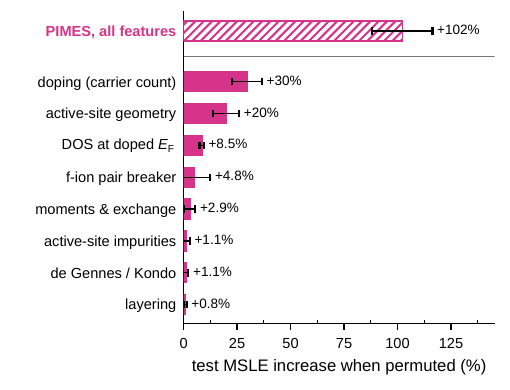}
\caption{Increase in test MSLE after shuffling each feature group in
full-data MAGPIE+\GEMS. We average five shuffles within each fold
and report the mean $\pm$ SD across the five folds. Hatching denotes all \GEMS\ features shuffled together.
Shuffling MAGPIE raises MSLE by 668\% (not shown).}
\label{fig:perm}
\end{figure}

To measure how strongly the trained MAGPIE+\GEMS\ model relies on a
feature group, we randomly reassign that group's values among all compounds
within each test fold and score the verified compounds in that fold (Fig.~\ref{fig:perm}). We move all values in the
group together to preserve their correlations. For example, when we
shuffle all 51 \GEMS\ features, a compound can receive another compound's
entire set of \GEMS\ descriptors while retaining its own MAGPIE features
and $\Tc$ label. We keep the model fixed and compare test MSLE before
and after shuffling.

Shuffling all \GEMS\ features raises test MSLE by 102\%. Shuffling one
group at a time identifies the same three leading groups as TreeSHAP
(Fig.~\ref{fig:shap}(a)). MSLE rises by 30\% for carrier count, 20\%
for active-site geometry and 8.5\% for the DOS at the doped Fermi level.

To measure how much predictive accuracy is lost when a group is
unavailable, we omit each of the eight \GEMS\ groups in turn and retrain
the model at full training size using the same folds, seeds and settings
as in the main text (Table~\ref{tab:ablation}). During retraining, the
model can learn to use related information in the remaining features.
For example, test MSLE rises by 20\% when we shuffle active-site geometry
but by only 0.2\% when we retrain without it (95\% interval, $-1.5\%$
to $1.9\%$). Omitting any one group raises overall MSLE by at most
3.3\%, compared with 4.1\% when we omit all of \GEMS.

\begingroup\interlinepenalty=10000
Across all compounds, only the increases from omitting carrier count
(2.1\%, 95\% interval, 0.1--4.2\%) and the DOS at the doped Fermi level
(1.9\%, 0.7--3.0\%) are statistically significant. For conventional
superconductors, omitting the DOS has the largest effect
(3.6\%, 1.8--5.5\%), consistent with the role of $N(\EF)$ in
phonon-mediated pairing~\cite{McMillan1968}. For cuprates,
omitting the $4f$-ion fractions gives the largest estimated increase
(7.8\%), although the interval includes zero ($-0.2\%$ to $17.2\%$).
For moments and exchange, all reported intervals include zero.\par\endgroup

\par\addvspace{9pt}
\noindent\begin{minipage}{\columnwidth}
\begin{table}[H]
\caption{Change in full-data MSLE (\%) when one \GEMS\ group is removed from MAGPIE+\GEMS\ (XGB, seed-averaged
predictions; positive, the error rises). Bold, the 95\% interval excludes zero. Full model, MSLE 0.433 overall, 0.535
for cuprates (2{,}459), 0.793 for the Fe- and Ni-containing class (837), 0.289 for conventional (3{,}843) and 0.430 for the four remaining classes combined (796).}
\label{tab:ablation}
\footnotesize
\begin{ruledtabular}
\setlength{\tabcolsep}{2pt}
\begin{tabular}{lrrrrr}
Removed group & All & Cuprate & \shortstack{Fe- and Ni-\\containing} & Conv. & Other \\
\hline
\revb{Carrier count}              & \textbf{+2.1} & +2.5 & +3.1 & +1.5 & +0.6 \\
DOS at doped $\EF$         & \textbf{+1.9} & +0.5 & +2.2 & \textbf{+3.6} & +1.2 \\
Active-site geometry       & +0.2 & $-$1.1 & +1.0 & +1.0 & +1.0 \\
Layering                   & +0.3 & +0.2 & +1.9 & +0.1 & \textbf{$-$2.3} \\
Active-site impurities     & $-$0.3 & $-$0.4 & +0.3 & $-$0.1 & \textbf{$-$2.1} \\
de Gennes / Kondo          & +0.8 & +1.7 & +1.4 & +0.4 & \textbf{$-$2.3} \\
$4f$-ion fractions       & +3.3 & +7.8 & +0.9 & \textbf{+0.9} & $-$1.7 \\
Moments \& exchange        & +0.4 & $-$0.2 & +1.9 & +0.9 & $-$1.6 \\
\end{tabular}
\end{ruledtabular}
\end{table}
\end{minipage}\par\addvspace{9pt}

\onecolumngrid
\section{The gain by superconductor class}
\label{app:class}
\label{app:lcclass}
\label{app:screening}

\par\addvspace{9pt}
\noindent\begin{minipage}{\columnwidth}
\begin{figure}[H]
\centering
\includegraphics[width=0.9\textwidth]{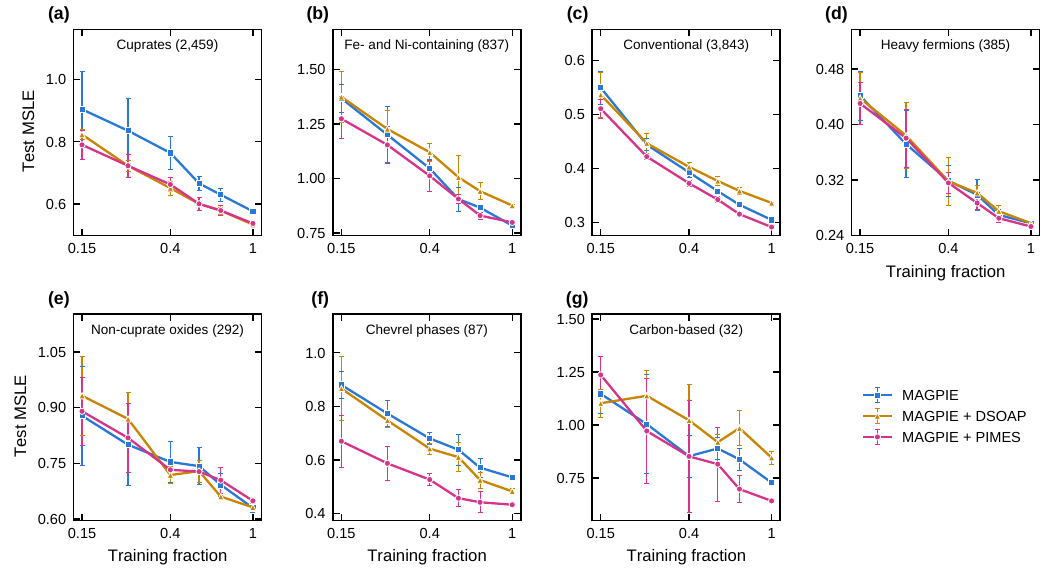}
\caption{Learning curves per superconductor class (XGB, curated labels; number of compounds in parentheses), from the
models of Fig.~\ref{fig:labels}(a); the class only selects the scored compounds. Points, mean of three seeds; error
bars, standard deviation over seeds.}
\label{fig:lcclass}
\end{figure}
\end{minipage}\par\addvspace{9pt}
\twocolumngrid

MAGPIE+\GEMS\ has a lower error than MAGPIE+DSOAP in five of the seven classes (Table~\ref{tab:class}), significant
for conventional superconductors (13.5\%, 9.3--17.5\%), Fe- and Ni-containing compounds (9.0\%, 0.8--16.6\%) and the 32
carbon-based compounds (24\%, 10--41\%). For the conventional and Fe- and Ni-containing
classes, MAGPIE+DSOAP has a higher mean error than MAGPIE. MAGPIE+\GEMS\
improves on both for conventional compounds. MAGPIE alone has the lowest
mean error for the Fe- and Ni-containing class. In cuprates DSOAP and
\GEMS\ help about equally (7.3\% and 6.6\% over MAGPIE), and for the non-cuprate oxides all three are within 3\%.
The learning curves show how these gains vary with training size (Fig.~\ref{fig:lcclass}).
The curves average MSLE over three seeds, whereas the percentage
reductions reported here are calculated after averaging each
compound's predictions over seeds. For conventional
superconductors the advantage over MAGPIE+DSOAP grows from 2.3\% at 15\% of the chemical systems to 13.5\% at full
data, significant from 25\% upward, and for the Chevrel phases it is 11--26\% at every size, consistent with a $\Tc$
that follows the electron count of the Mo$_6$ cluster.

\par\addvspace{9pt}
\noindent\begin{minipage}{\columnwidth}
\begin{table}[H]
\caption{Full-data MSLE per class (XGB, out of fold, seed-averaged predictions).}
\label{tab:class}
\begin{ruledtabular}
\begin{tabular}{lrccc}
Class & $N$ & MAGPIE & +DSOAP & +\GEMS \\
\hline
All           & 7935 & 0.450 & 0.463 & \textbf{0.433} \\
Cuprate       & 2459 & 0.573 & \textbf{0.532} & 0.535 \\
Fe- and Ni-containing & 837 & \textbf{0.778} & 0.872 & 0.793 \\
Conventional  & 3843 & 0.303 & 0.334 & \textbf{0.289} \\
Heavy fermion &  385 & 0.255 & 0.256 & \textbf{0.251} \\
Non-cuprate oxide & 292 & \textbf{0.625} & 0.628 & 0.644 \\
Chevrel       &   87 & 0.532 & 0.480 & \textbf{0.429} \\
Carbon        &   32 & 0.725 & 0.841 & \textbf{0.638} \\
\end{tabular}
\end{ruledtabular}
\end{table}
\end{minipage}\par\addvspace{9pt}

The verified non-superconductors, 15\% of the compounds, carry 36\% of the squared error of MAGPIE+\GEMS. Relative to MAGPIE+DSOAP, MAGPIE+\GEMS\ lowers MSLE by
12.2\% (6.2--18.0\%) on verified non-superconductors and by 3.0\% on
superconductors, with the latter interval including zero. When its predictions are used to rank compounds, MAGPIE+\GEMS\ also separates the superconductors from the verified
non-superconductors best (ROC-AUC 0.869, against 0.853 for MAGPIE+DSOAP and 0.859 for MAGPIE).

\section{\texorpdfstring{Controls for feature content and model choice}{Controls for feature content and model choice}}
\label{app:controls}
\revb{Extra features can lower the error of a tree ensemble for reasons unrelated to their content. These controls use grouped cross-validation as in Fig.~\ref{fig:labels}(a).} (i) \emph{Shuffled
descriptors.} Permuting the \GEMS\ rows across compounds keeps every feature and its distribution but breaks the
link to the compound. MAGPIE with shuffled \GEMS\ (MSLE 0.472) is worse than MAGPIE alone (0.453; 4.1\%,
1.9--6.2\%), whereas the real descriptors give 0.436. (ii) \emph{A different learner.} In a separate fit from the one in Table~\ref{tab:gnn}, a random
forest~\cite{Breiman2001} (300 trees, minimum leaf size 2, all features at each split)
gives higher errors than XGBoost. DSOAP and \GEMS\ each lower the
forest's error relative to MAGPIE by about 12\%. Adding \GEMS\ to
MAGPIE+DSOAP in this control lowers MSLE by 4.1\% (1.8--6.4\%) to 0.455\revb{, close to the 4.0\% of the separately fitted forest in Table~\ref{tab:gnn}}.
(iii) \emph{Both orders of combination.} Adding \GEMS{}
to MAGPIE+DSOAP with XGBoost lowers its error by 3.9\% (2.3--5.5\%),
whereas adding DSOAP to MAGPIE+\GEMS\ raises its error by an estimated 2.6\% (95\% interval, \revb{$-1.6\%$} to 7.1\%).

\onecolumngrid
\section{Published models and protocols}
\label{app:pipelines}
\label{app:random}
\par\addvspace{9pt}
\noindent\begin{minipage}{\columnwidth}
\begin{figure}[H]
\centering
\includegraphics[width=0.90\textwidth]{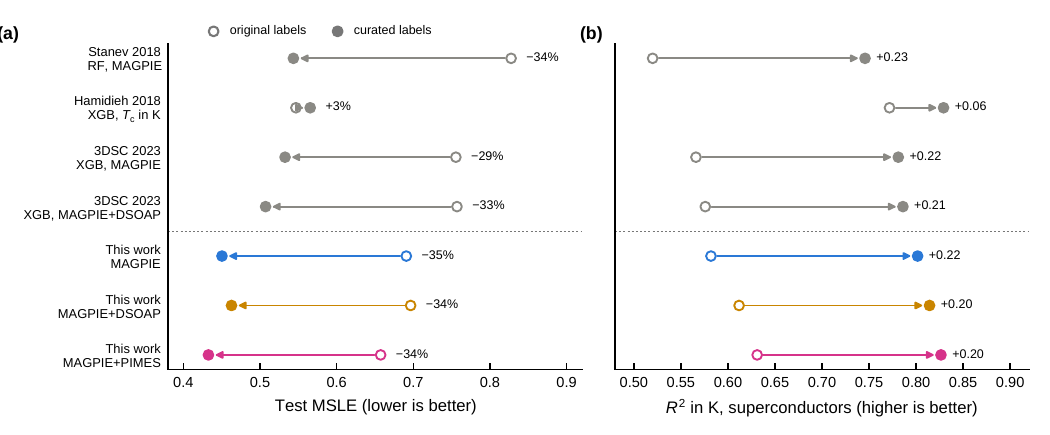}
\caption{Published $\Tc$ pipelines trained on the original (open symbols) and curated (filled) labels, on the same
grouped folds and scored on the 7{,}935 verified labels (seed-averaged predictions). (a) MSLE, with the
relative change; (b) $R^2$ in kelvin on the 6{,}777 superconductors. Grey, re-implemented pipelines of Stanev
\textit{et al.}~\cite{Stanev2018}, Hamidieh~\cite{Hamidieh2018} and 3DSC~\cite{Sommer2023}; colored, this work. Only
the pipeline of Ref.~\cite{Hamidieh2018} is trained on $\Tc$ in kelvin.}
\label{fig:litlabels}
\end{figure}
\end{minipage}\par\addvspace{9pt}
\twocolumngrid

\paragraph*{Published pipelines.}
We reimplement four pipelines using the grouped folds, seeds and
out-of-fold scoring of the main text. We follow the published choices
of features and settings with the adaptations below. For the Stanev
\textit{et al.}~\cite{Stanev2018} random forest (100 trees, 145 MAGPIE
features), we replace the original target $\ln\Tc$ above 10~K with
$\ln(1+\Tc)$ on all compounds so that the non-superconductors can be scored.
For Hamidieh's model~\cite{Hamidieh2018} we fit $\Tc$ in kelvin using
81 features (ten statistics of eight elemental properties from
mendeleev~\cite{mendeleev} and the element count). We use 374 trees of
depth 16, learning rate 0.02 and subsampling 0.5, and set negative predictions
to zero. For the two 3DSC models~\cite{Sommer2023} we fit
$\mathrm{arcsinh}(\Tc/2)$ by gradient boosting with default settings on
standardized MAGPIE or MAGPIE+DSOAP, omitting crystal-temperature,
symmetry and lattice features.

\paragraph*{Random splits and published models.}
Random splits can put related compounds in both training and test sets,
inflating apparent accuracy for prediction in new chemical
systems~\cite{Kapoor2023}. With random folds, test MSLE falls by 34--39\%
for the three representations (Fig.~\ref{fig:randomlit}\revb{(a)}). The relative reduction for MAGPIE+\GEMS\ versus MAGPIE+DSOAP
is 13.5\% (10.8--16.2\%) under random splits and 6.5\% under grouped splits
when scoring seed-averaged predictions.

\onecolumngrid
\par\addvspace{9pt}
\noindent\begin{minipage}{\columnwidth}
\begin{figure}[H]
\centering
\includegraphics[width=0.94\textwidth]{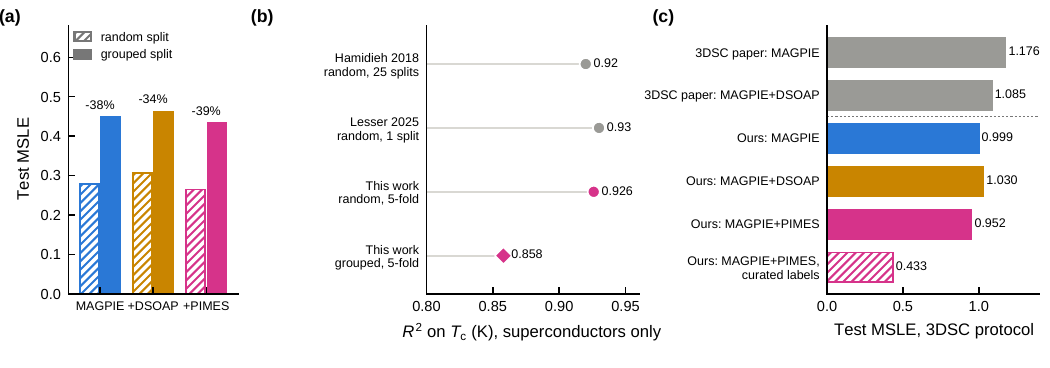}
\caption{Random versus grouped splits and published $\Tc$ models. (a) Full-data MSLE of the main-text models under
random (hatched) and grouped (solid) folds. (b) $R^2$ in kelvin for models trained and scored on superconductors only,
as reported by Hamidieh~\cite{Hamidieh2018} (random 2:1 splits, RMSE 9.5~K) and Lesser \textit{et
al.}~\cite{Lesser2025} (one random 80/20 split), and MAGPIE+\GEMS\ under random (RMSE 8.0~K) and grouped (RMSE
11.0~K) folds. (c) MSLE on the 3DSC benchmark protocol~\cite{Sommer2023}. Grey, values reported in
Ref.~\cite{Sommer2023}; colored, our models on the original labels of all 9{,}098 compounds; hatched, MAGPIE+\GEMS\
on the curated labels.}
\label{fig:randomlit}
\end{figure}
\end{minipage}\par\addvspace{9pt}
\twocolumngrid

Evaluated like the published superconductor-only regressions~\cite{Stanev2018,Hamidieh2018,Lesser2025} (random
splits, superconductors only), MAGPIE+\GEMS\ reaches $R^2=0.926$ in kelvin, on par with the Gaussian process
of Ref.~\cite{Lesser2025} (0.93, from a single split on which the features were also selected) and with a
16\% lower RMSE than Ref.~\cite{Hamidieh2018}; under the grouped split the same model reaches only
0.858. The protocol changes the score more than the published models differ, so random-split accuracies
cannot rank $\Tc$ models. For direct comparison with the 3DSC
benchmark~\cite{Sommer2023}, we use grouped folds and score all 9{,}098
compounds on their original labels (Fig.~\ref{fig:randomlit}\revb{(c)}).
MAGPIE+\GEMS\ lowers MSLE by 12\% relative to the best 3DSC model
(0.952 against 1.085), partly through the learner, since
our MAGPIE baseline already reaches 0.999 against 1.176. With the curated labels the error on the verified
compounds falls to 0.433, which is not directly comparable with the benchmark, scored on all 9{,}098 compounds and
their original labels.

\section{Feature definitions}
\label{app:features}
Table~\ref{tab:gems} lists the eight groups of \GEMS\ features. The $4f$-ion fractions are labeled ``$f$-ion pair breaker'' in Figs.~\ref{fig:shap}(a) and~\ref{fig:perm}.
We separate layering from active-site geometry and distinguish
\revb{active-site impurities}, de Gennes and Kondo terms, and $4f$-ion fractions
within the magnetic-impurity group of Fig.~\ref{fig:schematic}\revb{(c)}.
No descriptor requires a SuperCon class label.

CuO$_2$ planes, fullerides, bismuthates, BiS$_2$ compounds and matched
nonmetallic parents use the insulating branch. Among the rest, a Cr, Mn,
Fe, Co or Ni counting site with an anion triggers the magnetic-metal
charge-balance rule. Other cases, including unknown parents, use the
remaining branch. If neither a motif nor a projected DOS selects the active
element, we check Ce, Yb, U, Np and Pu, then eligible transition metals by
abundance, then other elements by electronegativity or abundance.

\onecolumngrid
\par\addvspace{9pt}
\noindent\begin{minipage}{\columnwidth}
\begin{table}[H]
\caption{The 51 \GEMS\ features. Counts in parentheses refer to columns
before reduction. The 42 moment and exchange columns enter as five principal
components fitted within each training fold. For missing-value handling see
App.~\ref{app:protocol}.}
\label{tab:gems}
\footnotesize
\begin{ruledtabular}
\renewcommand{\arraystretch}{1.14}
\setlength{\tabcolsep}{4pt}
\begin{tabular}{p{3.25cm}p{5.35cm}p{8.05cm}}
Feature & Physics & How obtained \\
\hline
\multicolumn{3}{l}{\textbf{\revb{Carrier count}}, six features per parent type, populated only for the assigned type (18)} \\
dn, dn\_abs & Signed and absolute carrier counts & Electrons per active unit, $\delta n$ ($-p$ per planar Cu), and $|\delta n|$ \\
n3d, n2d & Density proxies in $10^{21}$\,cm$^{-3}$ and $10^{14}$\,cm$^{-2}$ & $10^3\delta n x_{\rm act}/V_{\rm atom}$ and, for layers, $10^2\delta n/d_{aa}^2$ with lengths in \AA\ and active atom fraction $x_{\rm act}$ \\
ins\_parent, dn\_has & Insulating parent and count availability & Insulating flag from motifs or parent electronic data, undefined if unknown. The second flag records a finite $\delta n$. \\[2pt]
\multicolumn{3}{l}{\textbf{States at the Fermi level} (8)} \\
NEF & DOS in states per eV per formula unit & $N(\EF^{\prime})$ from the rigid shift in Eq.~(\ref{eq:rigid}) \\
NEF\_w01, dNdE & Local DOS and slope & Mean of $N(E)$ within 0.1~eV of $\EF'$; slope \\
NEF\_vol, NEF\_act & DOS per volume and per active unit & $N(\EF^{\prime})$ normalized by volume or active-unit count \\
frac\_d, frac\_lightp & Orbital character at $\EF'$ & Transition-metal $d$ and B, C, N, O $p$ shares \\
DOS\_has & Usable parent DOS & 1 only if the screened rigid-band estimate is available \\[2pt]
\multicolumn{3}{l}{\textbf{Active-site geometry} (10)} \\
cn, n\_short, n\_long & Occupancy-weighted coordination and short and long bond counts & Include ligands to $1.5d_{\min}$, or neighbors to $1.35d_{\min}$ without ionic ligands. Short bonds extend to $1.15d_{\min}$, where $d_{\min}$ is the shortest distance. \\
d\_short, d\_long, aniso & Mean lengths and anisotropy~\cite{Ohta1991,Pavarini2001} & Short and long means and their long-to-short ratio. Long distances require occupancy at least 0.25. \\
d\_aa & Active-site spacing & Shortest active--active distance \\
BVS & Bond-valence sum & $\sum_j o_j\exp[(R_0-d_j)/(0.37\,\text{\AA})]$ with ligand occupancy $o_j$~\cite{Brown1985,Brese1991} \\
MAD\_act, MAD\_dV & Electrostatic environment & Madelung potential at the active site; long- minus short-bond ligand \\[2pt]
\multicolumn{3}{l}{\textbf{Layering} (2)} \\
layered, n\_layers & Two-dimensionality & Active atoms in separated layers; layers per block \\[2pt]
\multicolumn{3}{l}{\textbf{\revb{Active-site impurities}} (3)} \\
\raggedright imp\_mag, imp\_nonmag, imp\_vac & Disorder, magnetic pair breaking & Share of active sites with magnetic or non-magnetic substituents or vacancies \\[2pt]
\multicolumn{3}{l}{\textbf{de Gennes and Kondo ions} (3)} \\
DG\_sum, DG\_max & Pair breaking by rare-earth spins~\cite{AbrikosovGorkov1961} & $\sum_R x_R(g_J-1)^2J(J+1)$; largest factor \\
DG\_kondo & Kondo ions & Atom fraction of Ce and Yb \\[2pt]
\multicolumn{3}{l}{\textbf{\boldmath$4f$-ion fractions} (2)} \\
k\_f4, k\_f4\_near & Potential hole localization~\cite{Fehrenbacher1993} & Ce, Pr and Tb fractions among neighboring spacer cations and in the nearest shell (within 0.1~\AA\ of the minimum) \\[2pt]
\multicolumn{3}{l}{\textbf{Moments and exchange} (42 columns reduced to 5 principal components)} \\
Local moments & Saturation moments & Bond valence and Hund filling give $2S\mu_B$ with coordination corrections. \revb{Trivalent Ce--Lu, U, Np and Pu ions} use $g_JJ\mu_B$. \\
Valence, itinerancy & Validity of the local-moment picture & Valence spread, metal--metal distance, covalency \\
\raggedright Magnetic-ion valence, dome & Nominal hole count and empirical dome~\cite{Presland1991} & Valence relative to a reference, $|p_{\rm nom}-0.16|$ and $\max[0,1-82.6(p_{\rm nom}-0.16)^2]$ \\
Exchange & Superexchange estimates & Paths between like ions ranked by $|J|$ from bond angles and distances~\cite{Goodenough1955,Kanamori1959}, path statistics and $\theta_{\rm CW}$ \\
\end{tabular}
\end{ruledtabular}
\end{table}
\end{minipage}\par\addvspace{9pt}
\twocolumngrid

\begingroup\interlinepenalty=10000
A rigid shift requires a metallic Materials Project match by reduced
formula, space group and structure, an available DOS and a change of at most
0.5 electrons per parent atom. We exclude parents with magnetization above
$0.05\,\mu_B$ per atom, \revb{parents containing Ce--Yb, U, Np or Pu} and elemental parents that fail
a Sommerfeld-coefficient check.\par\endgroup

The exchange rule assigns spin from the ion and its oxidation state
without the site-moment calculation's coordination correction. An exchange
path can therefore have a nonzero estimate even if the estimated site
moment vanishes. The nominal hole count $p_{\rm nom}$ uses formula valences
and differs in definition from the planar $p$ of Sec.~\ref{sec:gems}.

\onecolumngrid
\clearpage
\twocolumngrid
\bibliography{bib}

\onecolumngrid
\end{document}